\documentclass{aa}
\usepackage{graphicx}
\usepackage{txfonts}
\usepackage{hyperref}

\begin{document}

   \title{Impact chronology of leftover planetesimals II}
   \subtitle{Dynamical landscape and survival function}

   \author{R. Brasser\inst{1}\fnmsep\inst{2}\thanks{rbrasser@konkoly.hu}}
   \institute{Konkoly Observatory, HUN-REN CSFK\thanks{Hungarian Academy of Science Centre of Excellence}; Konkoly 
Thege Miklos St. 15-17, 
H-1121 Budapest, Hungary
    \and 
   Centre for Planetary Habitability, Department of Geosciences, University of Oslo; Sem Saelands Vei 2A, N-0371 
Oslo, Norway}
\authorrunning{Brasser}
   \date{}

\abstract
{After the formation of the Moon, the terrestrial planets were pummelled by impacts from planetesimals left over from
terrestrial planet formation.}
{This work attempts to quantify the fraction of planetesimals remaining (survival function) for different initial
conditions and tie the timescale to physical aspects of the inner solar system.}
{I ran dynamical simulations for up to 2 billion years using leftover planetesimals from the grand tack, depleted disc,
and implantation models of terrestrial planet formation. I used the CPU version of the Gravitational ENcounters with GPU
Acceleration (GENGA) N-body integrator, and the SWIFT RMVS3 integrator. I also ran additional simulations
for configurations of the inner solar system with fewer planets to understand planetesimal removal mechanisms and their
time scales. I fitted the survival function with a lower incomplete gamma function, which arises from the
diffusion approach to cometary dynamics. The choice of this function is built on a physical mechanism rather than a
mathematical one. I also computed the Hurst exponent of the evolution of the orbital energy to establish whether the
dynamics exhibits diffusion, and whether such diffusion is anomalous.}
{Most dynamical setups require two terms, suggesting that there are two scattering agents with different dynamical
time scales: Venus and Earth on the one hand, and Mars on the other. For Earth-crossing planetesimals with a gas giant
present, the first term has a typical timescale of 7 million years (Myr) and the second one of 60~Myr, while this is
increased to 30~Myr and 200~Myr when planetsimals begin only on Mars-crossing orbits. Without a gas giant the time
scales are typically 40~Myr and 200~Myr. The Hurst exponent for most dynamical cases have a mean value near 0.47 with a
wide range, suggesting the dynamics can be described as some form of anomalous diffusion.}
{The fitted dynamical time scales are strongly dependent on whether one or more gas giants are present in the problem,
because they add several nearby planetesimal sinks in the form of mean-motion and secular resonances that lead to
sungrazing. These sinks drastically reduce the total energy that planetesimals need to gain or lose to be removed, {
i.e. cumulative $\Delta (1/a) \ll 1/a$}; the dynamical lifetime is proportionally reduced as well. At late times the
survival function { appears to decline} as $S(t)\propto q-p\ln(t/{\rm yr})$, suggesting that some non-scattering
diffusion mechanism { akin to a continuous-time random walk with a broad distribution of waiting times} drives loss
from a meta-stable reservoir. A leftover population that only begins as Mars crossers has the best chance to reproduce
the lunar and martian impact chronologies. As such, after the Moon-forming event there were likely to be very few Earth
crossers, which places constraints on terrestrial planet formation models.}

\maketitle
%
%-------------------------------------------------------------------
\nolinenumbers
\section{Introduction}
It has been well established that the terrestrial planets experienced a protracted history of late
accretion subsequent to their formation. After core formation and the initial separation of the silicate reservoirs
(e.g. the crust and mantle), leftover planetesimals on planet-crossing orbits were consumed by the terrestrial bodies as
mass supplements \citep{Wetherill1977,Day2012}. This took the form of impact bombardment by comets \citep{Gomes2005},
planetesimals remaining after the primary phase of accretion \citep{Bottke2007}, and asteroids from the main belt
\citep{MintonMalhotra2010,Nesvorny2017a} and the purported E-belt \citep{Bottke2012}. This late accretion thermally,
structurally, and chemically modified solid surfaces, most of which is directly visible as craters today. \\

In modern times asteroids that venture near the Earth are typically injected onto Earth-crossing orbits from the main
asteroid belt through the $\nu_6$ secular resonance near 2.05~au, the 3:1 Jovian mean-motion resonance near 2.5~au, and
the Mars-crossing population \citep[e.g.][]{Gladman1997,MorbidelliGladman1998,Bottke2002,Granvik2018}. Main belt
asteroids are driven towards Mars-crossing orbits by numerous weak mean-motion, secular, and three-body resonances
\citep{Migliorini1998,NesvornyMorbidelli1998,MorbidelliNesvorny1999}, as well as the Yarkovsky effect
\citep{Farinella1998,FV1999,VF1998,VF1999,VF2000}. Once they reach Earth-crossing orbits their population declines
with a half life ranging from $\sim 2.3$~Myr for objects in the $\nu_6$ and 3:1 resonances
\citep{Gladman1997} to 60~Myr for the low-inclination Mars-crossers, to over 100~Myr for the high-inclination
Mars-crossers \citep{Migliorini1998,Michel2000,Bottke2002,FernandezHelal2023}. All of these timescales are much
shorter than the age of the solar system so that this population must be somehow replenished. \\

In the early Solar System the evolution time scales are governed by the speed at which the terrestrial planets scatter
planetesimals into a major sink, or until a collision occurs. Planetesimals left over from terrestrial
planet formation had a very different orbital distribution from that of the main belt today
\citep[e.g.][]{Morbidelli2018,Brasser2020,Nesvorny2022,Nesvorny2023}. Crater chronology provides a constraint on the
impact rates onto the Moon \citep[e.g.][]{Neukum2001,Werner2023} and Mars \citep[e.g.][]{WernerOdy2014,Werner2019}, but
there is no one-to-one correspondence with the survival function -- the fraction of planetesimals
remaining -- \citep{Brasser2025b} at late times. In addition, dynamical models have difficulty reproducing the
e-folding time of the Neukum and Werner chronologies, resulting in impact rates that are generally too fast
\citep{Morbidelli2018,Brasser2020,Nesvorny2022,Brasser2025b}.\\

The reason for these discrepancies could be that the initial conditions of the planetesimals at the time of the
Moon-forming event were not consistent with the population that produced the current craters on the Moon and Mars. Both
\citet{Morbidelli2018} and \citet{Brasser2020} relied on leftover planetesimals from terrestrial planet simulations in
the framework of the grand tack (GT) model \citep{Walsh2011}, \citet{Nesvorny2022,Nesvorny2023} relied on results from
the annulus model \citep{Hansen2009}, and \citet{Brasser2025b} on Depleted Disc \citep{Izidoro2014} and implantation
\citep{Brasser2025a}. Yet none of these initial conditions appear to reproduce the impact rate advocated
by the established crater chronologies with a good degree of satisfaction, and many different models of terrestrial
planet formation are present in the literature. These models likely produce different leftover populations, but not
all models can be tested.\\

This work is a continuation of \citet{Brasser2025b}. Instead of focusing on reproducing the crater chronologies I
quantify the survival function and map the dynamical landscape of leftover planetesimals for several different
initial conditions. This will assist me in constraining the initial conditions that could result in a slow impact rate
onto the Moon and Mars and which terrestrial planet formation models best reproduces this distribution.

\section{Theoretical background}
\label{sec:theory}
\subsection{From diffusion time to dynamical lifetime}
\cite{VanWoerkom1948} developed a Fokker-Planck diffusion equation for the evolution of the absolute orbital binding
energy, $x \equiv 1/a$, of long-period comets under the assumption that each comet experienced an energy
perturbation from the giant planets of magnitude $\delta x$ with each perihelion passage. The equation is valid so long
as $|\delta x| \ll x$ and can be solved analytically under specific boundary conditions
\citep{VanWoerkom1948,Yabushita1980,HT2024}. The natural time scale that arises is the time it takes for the orbital
energy to change by itself, and is $t_{\rm D}=x^{-3/2}[x/D(x)]^2$ \citep{Duncan1987}, where $D(x)$ is the
root-mean-square (rms) energy perturbation per cometary perihelion passage (the 'diffusion coefficient'). \\

In the case of long-period comets their extremely low binding energies makes them susceptible to indirect planetary 
perturbations arising when the centre of motion switches between barycentric and heliocentric 
\citep{Carusi1987,Chambers1995}. They thus experience an energy perturbation at each perihelion passage. For
planetesimals in the inner solar system crossing the orbits of the terrestrial planets this centre-of-mass switching is
irrelevant. Instead, planetesimals experience perturbations to their orbital energy through encounters with the inner
planets. Therefore, one may argue that the diffusion equation is still applicable if the following modifications are
considered: i) $D(x)$ represents the rms energy perturbation whenever a planetesimal has a close encounter with a
terrestrial planet; ii) account for the Poisson distribution of waiting times between planetary encounters, and iii)
the total required amount of energy change takes into account the various sinks other than ejection: collision, a
secular resonance, or a jovian mean motion resonance \citep[e.g.][]{Farinella1994,Migliorini1998,Gladman2000}. \\

I tackle the first modification as follows. Under the impulse approximation $D(x) \sim 2U\gamma x_p = \frac{4 \cdot
3^{1/3}\mu^{2/3}}{U}x_p$. Here $U$ is the magnitude of the planetocentric velocity vector $\vec{U}$, { which is
defined as $\vec{U}=(\vec{v_{\rm p}}-\vec{v_{\rm K}})/|{\vec{v_K}}|$, where $\vec{v_p}$ is the heliocentric velocity
of the planetesimal, and $\vec{v_K}$ that of the planet. Furthermore} $\gamma$ is the
deflection angle, $\mu=\frac{m_p}{M_\odot}$, $x_p$ is the orbital energy of the planet, and I assumed that the impact
parameter $b$ is equal to the reduced Hill sphere $r_{\rm H} = 3^{-1/3}\mu^{1/3}$. When $U \sim 0.6$, { which is
the typical value for planetesimals left over from terrestrial planet formation,} I compute $\gamma
\sim 2\times10^{-3}$ radians (0.1$^\circ$) for both Venus and Earth and $D(x) \sim 2\times10^{-3}$~au$^{-1}$ per
encounter with Earth, and $3\times 10^{-3}$ for Venus; the rms value is roughly a factor of two higher because of a low
number of deep encounters. In \citet{Brasser2025b} I modelled the evolution of a planetesimal through encounters of
planetesimals with Venus and Earth in the Monte Carlo manner of \citet{Arnold1965} using the equations developed in
\citet{Opik1951}; I now added Mercury and Mars. From these models I obtain the rms values of $D(x) \sim 6 \times
10^{-3}$~au$^{-1}$ for Venus and $D(x) \sim 4 \times 10^{-3}$~au$^{-1}$ for Earth when $U > 0.5$. A collision occurs
when the impact parameter $b_{\rm col}=R_{\rm p}(1+U_{\rm esc}/U)^{1/2}$ , where I defined $U_{\rm esc}=v_{\rm
esc}/v_K$. I report from the same numerical experiments that the rms eccentricity change per encounter is $D(e) \sim
2\times 10^{-3}$ for both planets when $U>0.5${ ; here $D(e)$ is the rms change in eccentricity per planetary
encounter}.\\

The second modification is to lengthen the diffusion time scale due to the waiting intervals between planetary
encounters. { This approach is purely statistical and does not take into account temporary protection from
encounters due to mean-motion resonances or $e-\omega$ coupling from the Lidov-Kozai mechanism
\citep{Lidov1962,Kozai1962}.} To do so I multiply the diffusion time scale by the reciprocal of the probability per
revolution of the planetesimal entering the Hill sphere of a terrestrial planet, which is given by \citep{Opik1951}

\begin{equation}
    \frac{1}{p}=\frac{\pi |U_x| \sin i}{r_{\rm H}^2 U}.
\end{equation}
Here $U_x$ is the
$x$-component of the encounter velocity, and $i$ is the inclination. This equation is applicable when $i,U_x \gg r_{\rm
H}$ \citep{Dones1999}. The initial
conditions in \citet{Brasser2025b} have a typical value of $[\pi \sin i |U_x|]/U$ for Venus, Earth and Mars that ranges
from 0.45 to 0.66, $\langle U \rangle \sim 0.65$, and for Earth and Venus $r_{\rm H} \sim 0.01$ while for Mars it
is a factor of two lower. This means that an encounter happens every $\langle a \rangle^{3/2}/p \sim 10$ kyr per 
planet, though there is a substantial variation; for an ensemble of planets the harmonic mean of the
encounter timescales should
be used \citep{Arnold1965}. \\

For the third modification, I rely on there being many sinks in the problem. { Simulations indicate that the
typical} total required change in energy { for elimination is} $\Delta x_{\rm tot}\approx 0.15$~au$^{-1}$ rather
than $x$. { This values arises because generally planetesimals are removed by the energetically closest sink.} Taking
all these modifications into account, the modified diffusion time scale becomes

\begin{equation}
 t_{\rm D}=225\frac{\pi |U_x| \sin i}{U}\left(\frac{0.01}{r_{\rm
H}}\right)^2\left(\frac{a}{1\,{\rm au}}\right)^{3/2}\left(\frac{\Delta x}{0.15\,{\rm 
au}^{-1}}\right)^2\left(\frac{10^{-3}\,{\rm 
au}^{-1}}{D(x)}\right)^2,
\label{eq:td}
\end{equation}
where the unit is Myr. With the above modifications the timescale computed in equation~(\ref{eq:td}) is better thought
of as a typical dynamical lifetime rather than a diffusion time. Setting $D(x) \sim 4\times 10^{-3}$~au$^{-1}$ as the
average for both Venus and Earth the number of encounters through the Hill sphere of Earth and Venus before elimination
is approximately $(0.15/4\times10^{-3})^2 \sim 1400$. The estimated waiting time between encounters with Venus and
Earth is 10~kyr so that the dynamical lifetime becomes of the order of 14~Myr. For encounters with Mars the deflection
angle is about an order of magnitude lower, and the rms change in energy is $D(x) \sim 4 \times 10^{-4}$~au$^{-1}$; the
resulting diffusion time is about an order of magnitude longer, 250~Myr. The rms change in eccentricity is $D(e) \sim 2
\times 10^{-4}$. These timescales should appear in the numerical simulations.

\subsection{Survival function}
\citet{Yabushita1980} solves the Fokker-Planck diffusion equation under the assumption that all particles initially
have the same orbital energy, and that particles are removed once their orbital energy reaches 0 (absorbing boundary).
In addition to collisions, the major sinks in the inner solar system are the $\nu_5$ and $\nu_6$ secular resonances,
and 3:1 mean-motion resonance with Jupiter \citep{Farinella1994,Migliorini1998,Gladman2000}; these act as absorbing
boundaries similar to that assumed by \citet{Yabushita1980}. In the next sections I show that the 5:1 mean-motion
resonance with Jupiter is also an important sink. The diffusion approximation should be valid because
for the problem studied here $|x| \gg D(x)$. As such, I { attempt to use the functional form} computed
by \citet{Yabushita1980} for comets. { This approach is not without problems. The survival function of
\citet{Yabushita1980} is applicable when there is a single entity that causes diffusion -- (distant) encounters with
Neptune -- together with a single sink. In the inner solar system there are multiple planets doing the scattering with
different masses and therefore different energy kicks/diffusion coefficients. The equations from \citep{Yabushita1980}
are also only valid when the initial energy distribution of planetesimals is a delta function, which the initial
conditions of \citet{Brasser2025a} are not. And last, planetesimals can, but seldom do, switch between being scattered
by Earth and Venus on the one hand, and Mars on the other. Nevertheless, with these caveats in mind I will attempt to
employ it here because it is based on the physics of distant encounters. Its form is} given by

\begin{equation}
 S(t) = \gamma(2,z)\equiv1-(1+z){\rm e}^{-z},
\end{equation}
where $z=8t_{\rm D}/t$, $\gamma(2,z)$ is the lower incomplete gamma function, and e is the base of the natural
logarithm.
The mean lifetime is $8t_{\rm D}$ \citep{Dobrovolskis2007} and $S(t) \propto t^{-2}$ when $t\rightarrow \infty$.

\section{Numerical simulations: initial conditions and methods}
\label{sec:methods}
In this work I made use of the numerical N-body integrators Genga \citep{GrimmStadel2014,Grimm2022} and SWIFT RMVS3 
\citep{LevisonDuncan1994}; for Genga I only used the CPU version. Genga's implementation does not allow for close 
encounters with the Sun, so that in \citet{Brasser2025b} I could not reliably tabulate the end states of planetesimals. 
I therefore reran the simulations of \citet{Brasser2025b}, and many others described below, with RMVS3 to
establish planetesimals' end states. All initial conditions, survival analysis code and Genga parameter file can be
found on
{\href{https://zenodo.org/records/22939497?token=eyJhbGciOiJIUzUxMiJ9.
eyJpZCI6IjBhOTc4NzMyLWVlZDItNDgxOC1hMjliLTEwZjQxODFkZjM4YSIsImRhdGEiOnt9LCJyYW5kb20iOiJmNjBkZWRiZTlhOWEwNzU5Y2RkYjlhMWI1
ZmFlOTRhMiJ9.h7ygU3E4870SAyYUKnspzrQ443O5xpsz-9yNAu6VFXnm1kl-zWTHHI0ErZQRmAOT1wKYXhPexHLm4qCemLGSag}{Zenodo}}. { In
all the simulations tidal breakup of planetesimals due to close planetary encounters or the Sun,
planetesimal-planetesimal collisions and the Yarkovsky effect are not included. The effect of Yarkovsky and
collisional fragmentation will be incorporated in future studies.}

\subsection{Continuation of existing simulations}
\begin{figure*}
\resizebox{\hsize}{!}{\includegraphics{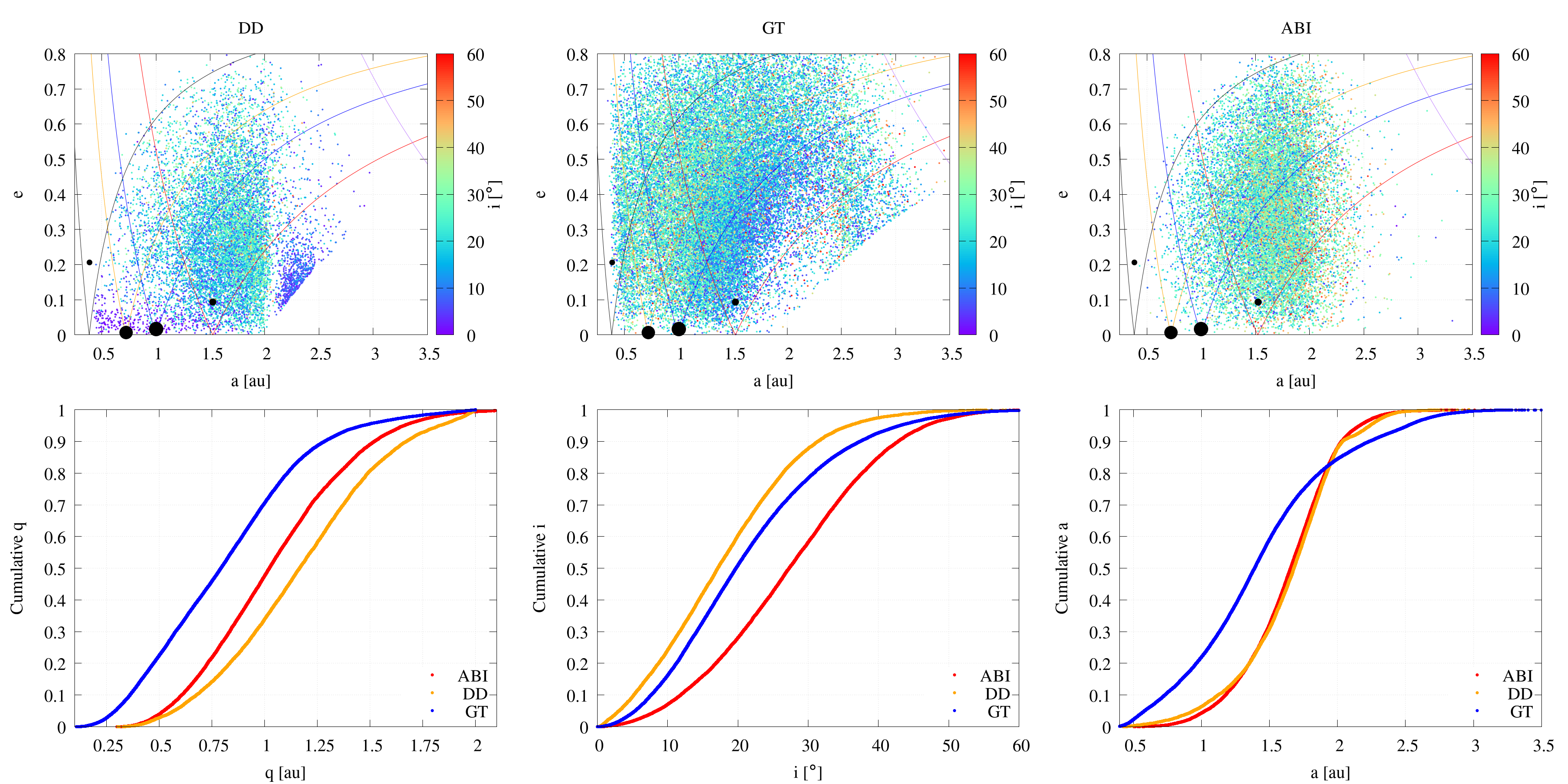}}
\caption{Initial distributions in orbital space of test particles for three different terrestrial planet
formation models (top), and cumulative distributions (bottom) of perihelion (left), inclination (middle) and semi-major
axis (right). Updated from \citet{Brasser2025b}.}
\label{fig:tpinit}
\end{figure*}

In \citet{Brasser2025b} I reported on three sets of 16 simulations that I ran with Genga whose initial conditions
were taken from terrestrial planet formation simulations of the Grand Tack (GT) model \citep{Walsh2011}, the Depleted
Disc (DD) \citep{Izidoro2014}, and the implantation model (ABI) \citep{Brasser2025a}. { The initial
distributions of the orbital elements of the planetesimals were taken after 60~Myr of terrestrial planet formation
simulations, so that the planetesimal distribution roughly coincided with the Moon-forming event. I assume here that
one or more of these distributions and their subsequent survival functions are a proxy for the past decline of the
planetesimal population in the real solar system.} Here I have rerun these with SWIFT RMVS3 for 1 Gyr spread across 64
simulations per set with 2048 planetesimals each. I have also run a new set of DD simulations with both Genga and RMVS3
wherein the maximum initial perihelion distance is 2~au rather than 2.1~au, and I have extended the DD and ABI
simulations from 1~Gyr to 2~Gyr with Genga. I have not done this with RMVS3 because the speed is less than half that of
Genga and, as I will show below, the overall rate of decline between both codes is very similar. { The
orbital distributions of the planetesimals are shown in Fig.~\ref{fig:tpinit}.}

\subsection{Limited number of planets}
I have run large sets of simulations both with Genga and RMVS3 wherein I restricted the number of planets 
\citep{Michel1996} to understand the processes that shape the survival function and to establish how it
depends on the various sinks in the full problem. All massless planetesimals in simulations with Venus and Earth begin
their orbits with perihelion $q<1$~au and aphelion $Q>0.72$~au. { The reason for this setup is that I am curious to
know what is the typical timescale on which Earth- (and Venus-) crossing planetesimals are removed, and whether it
comports with the idea proposed in \citet{Brasser2025a} that the timescale $\tau_2 \sim 30$~Myr is the result of
scattering by these two planets. Furthermore, by making every planetesimal cross at least one planet I am able to
directly compare the outcome of the N-body simulations with an \"{O}pik Monte Carlo approach.\\

The initial semi-major axis, perihelion and inclination are drawn from the distributions in \citet{Brasser2025b}, shown
in Fig.~\ref{fig:tpinit}}. The steps are as follows: i) I compute a random semi-major axis from a logistic distribution
with mean $\langle a \rangle = 1.65$~au and standard deviation $\sigma_a = 0.32$~au, and if $a<q_{\rm min}$ I start
again; ii) I compute a random perihelion from an offset Rayleigh distribution with $q_{\rm min}=0.35$~au and $\sigma_q =
0.64$~au, and with $q<1$~au; iii) I compute the eccentricity from $a$ and $q$ with the requirement that $Q>0.72$~au; and
iv) I compute the inclination from a Rayleigh distribution with $\sigma_i=17^\circ$. The other three angles are
uniformly random on a circle. \\

The time step is 7.035~d (Genga) or 0.02~yr (RMVS). The inner removal radius is 0.05~au (RMVS), or 0.1~au (Genga) and 
the outer removal radius is 10, 20 or 40~au. Simulations that only contain Mars or another planet have the same
underlying distributions, but with the restrictions $1.3<q<1.7$~au and $a>1.37$~au. In these simulations the inner
removal radius is 1~au and the time step is 14.61~d (Genga). The number of planetesimals with RMVS is 256 or 512, and
with Genga 1024 or 2048. Each set had 16 simulations for Genga and 64 for RMVS3. In Genga I keep track of encounters
with the terrestrial planets within 60~$R_p$; RMVS3 automatically counts the number of times a planetesimal enters the
Hill sphere of a planet.

\subsection{Regular or anomalous diffusion?}
The analysis presented in Section~\ref{sec:theory} assumes that the planetesimals encountering the terrestrial planets
are undergoing diffusion in orbital energy akin to a random walk. One way to establish this is to compute the Hurst
exponent of the variations in orbital energy as the planetesimals evolve. I have followed a running-window method
similar to that of \cite{BaileyMalhotra2009} except that I use $1/a$ rather than the semi-major axis as the variable,
and I use six window lengths of $0.1\times2^{n}$~kyr, with $n=1\ldots6$. The Hurst exponent, $H$, is computed from the
mean-square displacement from an initial value as $\langle (\Delta x)^2 \rangle = Dt^{2H}$, where $D$ is a constant. A
Hurst exponent of 1/2 implies that the system retains no long-term memory and the changes in orbital energy per
encounter are uncorrelated. For ither values of $H$ the diffusion is anomalous: when $\frac{1}{2}<H<1$ there is some
autocorrelation in the system and positive or high values are usually followed by more of the same, while when
$0<H<\frac{1}{2}$ the changes are usually anti-correlated and revert back to the mean. The expectation is that $H\sim
\frac{1}{2}$ for encounters with the terrestrial planets, similar to some of the Centaurs studied by
\citet{BaileyMalhotra2009}.

\subsection{Chronological fits}
In \citet{Brasser2025b} I fitted the survival function as a { hyperexponential distribution}
\begin{equation}
    S(t) = \sum_{i=1}^N \alpha_i\, {\rm e}^{-t/\tau_i},
    \label{eq:survexp}
\end{equation}
where the constants $\alpha_i$ are weights adding up to 1, and the variables $\tau_i$ are e-folding times. I found that
generally the number of exponential terms ($N$) ranges from two to four. \\

{ In addition to the hyperexponential distribution above} I propose an alternative fit, namely { a hyper series
of lower incomplete gamma functions, given by}
\begin{equation}
    S(t) = \sum_{i=1}^N \alpha_i\, \gamma(2,\tau_i/t),
    \label{eq:survgam}
\end{equation}
where the $\tau_i$ are fitting constants and are related to the diffusion time. { In \citet{Brasser2025b} it was
not obvious which term corresponded to which sink, or to which process, which motivated my choice to use the fit with
lower incomplete gamma functions.} The {physical} idea here is that if the planetesimals are undergoing (anomalous)
diffusion in orbital energy from encounters with the terrestrial planets then their decline is expected to
follow the solution from \citet{Yabushita1980} {to some degree}. Using two or more lower incomplete gamma functions
with different timescales can have multiple interpretations. \citet{Yabushita1980} obtained the $\gamma(2,\tau/t)$
solution under the assumption of an absorbing wall at $x=0$ as well as starting all planetesimals with a fixed initial
energy, i.e. initially the energies were distributed as $\delta(x-x_0)$. Fitting the decline with two gamma functions
could naively suggest that there are initially two different populations with different decay timescales; the initial
conditions show a smooth distribution in initial orbital energies, however. A more likely explanation is that the
different fitting timescales are the result of two different agents causing the decline in the population: Venus and
Earth on the one hand (coupled with some planetesimals initially being very close to the $\nu_6$ secular and 3:1
mean-motion resonances), and Mars on the other hand. { Nevertheless, for the sake of completeness I will also fit
the results with a hyperexponential distribution.}

\section{Results}
\label{sec:results}

In this section I discuss the results of the numerical simulations. For matters of flow I have decided to first discuss
the cases with fewer planets and work up to the full simulations at the end.

\subsection{Earth and Venus (EV)}
This configuration and the next is an almost perfect \"{O}pik Monte Carlo problem that can be numerically
integrated \citep{Dones1999,Gladman2000}. It has four sinks: collision with two planets, the Sun (i.e. removal at the
inner edge of the simulations), and 'ejection' (here $r>20$~au). The initial population has $\langle U \rangle = 0.64$
for both planets. The average collision impact parameter $b_{\rm col} \sim 1.2$~$R_V$ for Venus and 1.3~$R_\oplus$ for
Earth. The expected total number of encounters in the Hill sphere until a collision is almost guaranteed is $N_\oplus =
(235/1.2)^2 \sim 38\,400$ for Earth and 20\,400 for Venus. The total change in energy until a collision is almost
certain to occur is then $\Delta x_{\rm max}\sim 0.78$~au$^{-1}$ for Earth and 0.85~au$^{-1}$ for Venus, so that
'ejection' ($r>20$~au) and collision are about equally probable: the impact probability with Venus is 28\%, with Earth
it is 23\% and ejection or venturing too close to the Sun has a chance of 29\% (RMVS) or 45\% (Genga); I have taken the
average collision probabilities between Genga and RMVS. The reason for the higher removal as collision with the Sun in
the Genga simulations is because the inner truncation radius is set twice as high. The simulations yield an average
number of encounters, and 2$\sigma$ intervals, with Venus of $5100^{+12300}_{-4910}$ (so that the expected total
energy change $\mathbb{E}[\Delta x_{\rm tot}] = 0.42$~au$^{-1}$), and $7350^{+13700}_{-6810}$ with Earth (and thus
$\mathbb{E}[\Delta x_{\rm tot}] = 0.35$~au$^{-1}$); in the simulations the median energy change per particle until
removal is $\Delta x_{\rm tot}=0.48$~au$^{-1}$. The survival function for both the Genga and RMVS simulations
is plotted in Fig.~\ref{fig:decayall}. I will only show the averaged values over all simulations per set. In
Appendix~\ref{sec:highn} I will discuss the uncertainty in these curves using the Kaplan-Meier estimator
\citep{KaplanMeier1958}. I fit the survival function with two lower incomplete gamma functions with timescales
$\tau_1=40$~Myr and $\tau_2=213$~Myr. The fitting constants are listed in Table~\ref{tab:chronfit}{; fits with the
hyperexponential distribution are listed in Appendix~\ref{sec:hyper}. The probabilities of the various particle end
states are listed in Table~\ref{tab:endstates}.} Using $\Delta x = 0.5$~au$^{-1}$ in the diffusion timescale
for encounters with Venus and Earth becomes $t_{\rm D}\sim100$~Myr. \\

\begin{figure*}
\resizebox{\hsize}{!}{\includegraphics{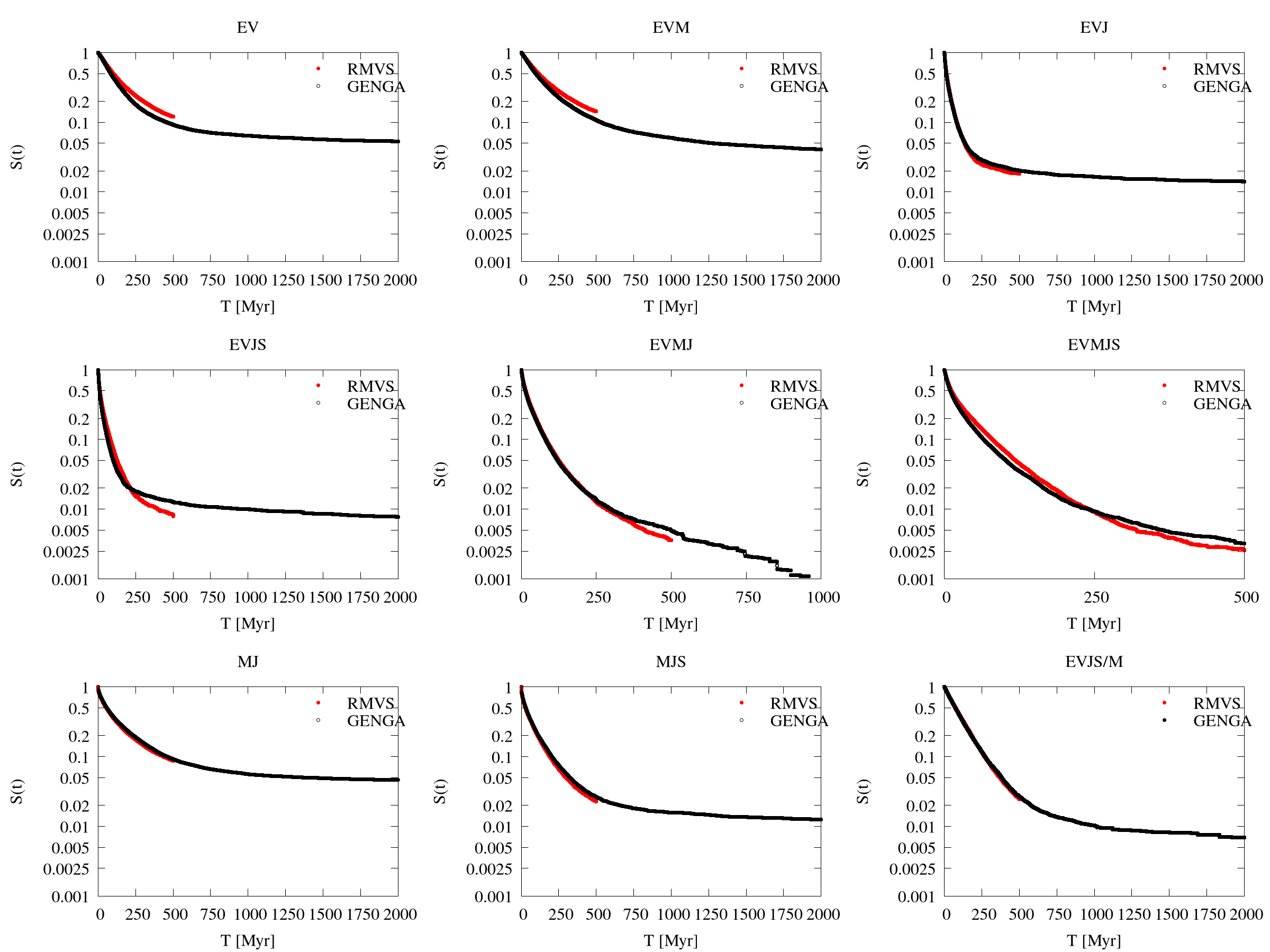}}
\caption{Decay for various configurations}
\label{fig:decayall}
\end{figure*}

\begin{figure*}
\resizebox{\hsize}{!}{\includegraphics{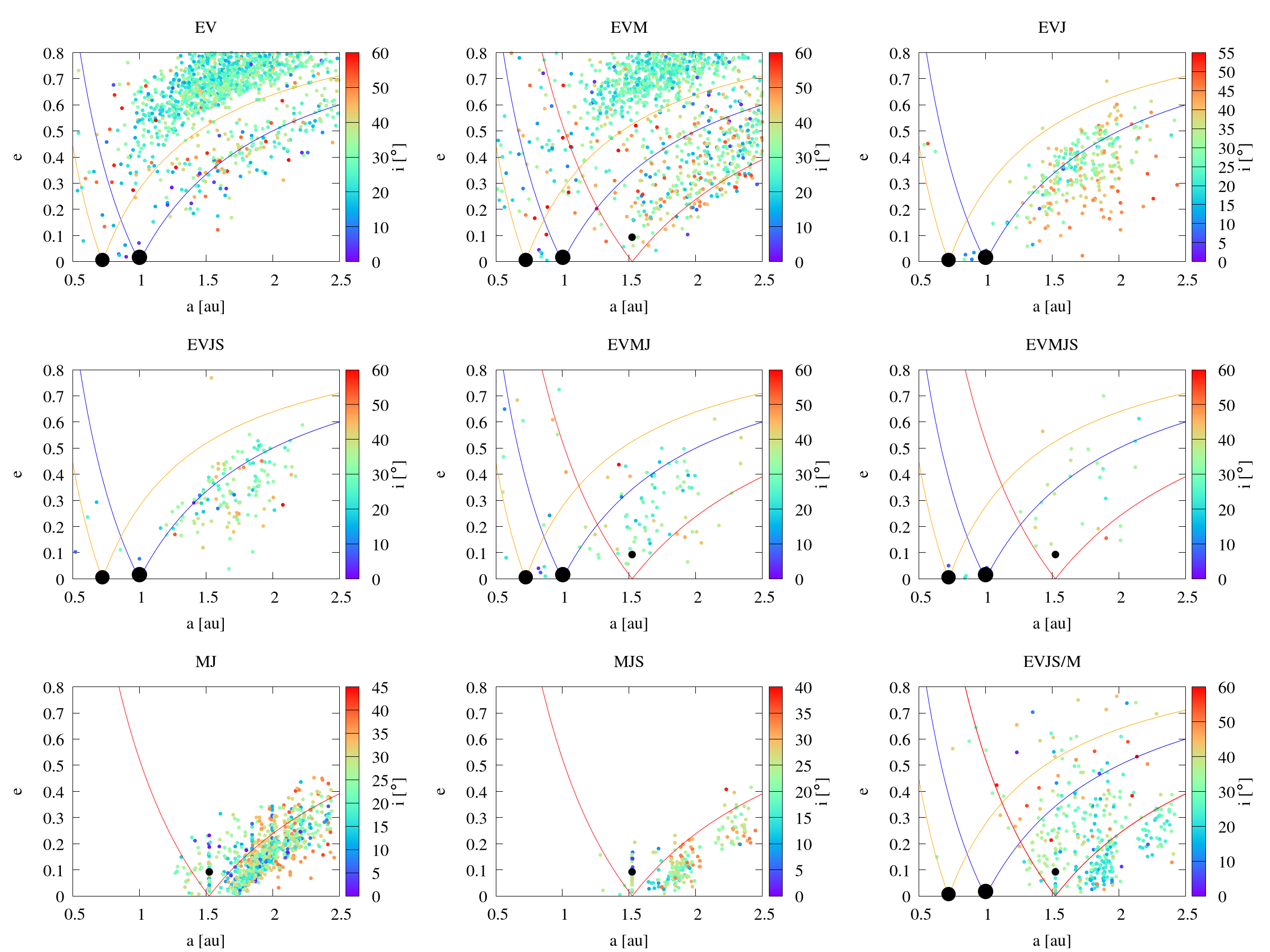}}
\caption{Orbital distribution of remaining planetesimals after 1 Gyr from Genga; EVMJ and EVMJS are plotted after
500~Myr because not all simulations reached 1~Gyr.}
\label{fig:tpend}
\end{figure*}

Particles that remain (Fig.~\ref{fig:tpend}) are mostly on highly eccentric and highly inclined orbits, with
$\langle U \rangle \gtrsim 0.8$, which would require many more encounters to be removed than those with low(er) values
of $U$. However, more than half of the particles that are left have never encountered Earth or Venus: they are
executing Lidov-Kozai cycles but with $\omega$ librating around 180$^\circ$ \citep{MT1996}: the nodal crossings are at
perihelion and aphelion, and they never encounter a planet. This is an inner solar system analogue of a stable
configuration found in the outer solar system for objects beyond Neptune \citep{TM1996}.

\subsection{Earth, Venus and Mars (EVM)}
The addition of Mars results in a decline that is very similar to the case with only Venus and Earth. Encounters
with Mars decouple some of the planetesimals that are in Lidov-Kozai libration with Earth or Venus, so that many of the
survivors are only Mars crossers with a long semi-major axis. The impact probability with Venus is 28\%, with Earth it
is 22\%, with Mars it is 2.2\%, and ejection or venturing too close to the Sun has a chance of 26\% (43\%). The average
number of encounters with Venus is $4960^{+12300}_{-4780}$, with Earth it is $6830^{+12700}_{-6350}$ and with Mars it
is $1350^{+2760}_{-1220}$, so that $\mathbb{E}[\Delta x_{\rm tot}] = 0.015$~au$^{-1}$ from encounters with Mars. All
planetesimals began on Earth-crossing orbits so the number of encounters with Mars is much lower than with Earth or
Venus since Mars tends not to decouple objects from the more massive planets. Hence martian encounters are more
serendipitous and do not amount to a significant total energy change. The decay is slightly slower than in the EV case
and could suggest a slow decline for the whole population.\\

\begin{figure}
\resizebox{\hsize}{!}{\includegraphics{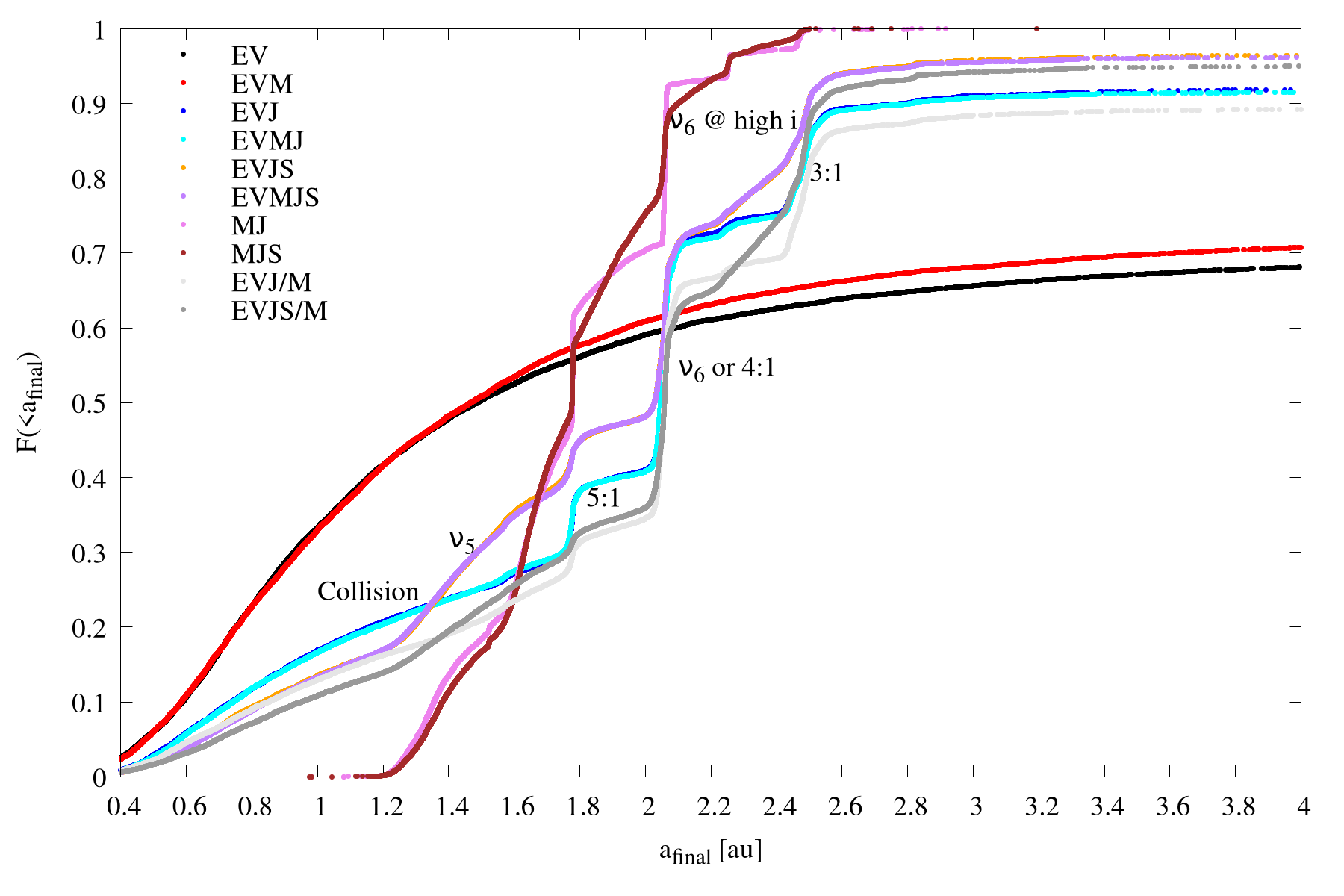}}
\caption{Semi-major axis at time of death with RMVS3. Major sinks are labelled.}
\label{fig:afate}
\end{figure}

One way to understand what specific sink eliminated the planetesimals is to plot the final semi-major axis
upon elimination, $a_{\rm f}$. This is shown in Fig.~\ref{fig:afate}; for clarity I have removed the few hyperbolic
cases. The curves for the EV and EVM cases are very similar, and they are sigmoid in $\ln a_{\rm f}$.

\subsection{Earth, Venus, and Jupiter (EVJ)}
With the addition of Jupiter to the Earth and Venus the dynamical environment changes substantially. Jupiter
introduces several new particle sinks into the problem: the 3:1, 4:1 and even 5:1 mean-motion resonances, located at
2.51~au, 2.06~au and 1.79~au, which all lead to sungrazing orbits with various efficiencies \citep{Tsiganis2002}. At
high eccentricity the width of these resonances is greater than the typical value of $D(x)$ from the terrestrial planets
\citep[e.g.][]{Gallardo2006}. The addition of these sinks implies that planetesimals no longer need to wait for either a
collision or ejection to be eliminated. Instead, they can be rapidly removed (in less than a few Myr) through
sungrazing if they are scattered into one of the jovian mean-motion resonances.\\

The rate of decline of the population is then determined by the rate at which the Earth and Venus can scatter the
planetesimals into a jovian resonance; reaching these resonances requires a total energy change that is much less than
ejection, and thus usually requires fewer encounters than collision or ejection. Taking the 4:1 as the nearest sink, the
typical required energy change is of the order of $\Delta x_{\rm tot} = 0.15$~au$^{-1}$, requiring around 1500
encounters. The average number of encounters obtained from the RMVS simulation is $2130^{+8150}_{-2120}$ for Venus and
$2650^{+8900}_{-2620}$ for Earth, roughly consistent with what was estimated. The impact probabilities are 12\% for
Venus and 8.5\% for Earth, while removal through ejection and sungrazing is about 75\% (65\% is through sungrazing
alone) and the median $\Delta x_{\rm tot} = 0.16$~au$^{-1}$. Of note is that those planetesimals that reach Jupiter need
about 100 encounters to be eliminated.\\

For the first 800~Myr the survival function can be fit with two lower incomplete gamma functions, with $\tau_1 =
7.4$~Myr and $\tau_2 = 61.8$~Myr. The initial rapid decline is due to sungrazers: planetesimals whose orbital energy is
close to a jovian mean-motion resonance require only a few encounters to be pushed in to it, after which they are very
rapidly removed. After nearly 1~Gyr the survival function switches { to a different regime}.\\

{ At very late times, usually after 0.5 to 1~Gyr, the decline is very slow because most planetesimals are beyond
Mars on meta-stable orbits. It is possible to fit the decline with an exponential or a linear function $S(t)
\propto q-pt$. However, in the asteroid belt as well as in the outer solar system the observed survival function seems
to be of the form $S(t) \propto q-p\ln(t/{\rm Myr})$ \citep{HolmanWisdom1993,MintonMalhotra2010}, so that I decided to
adopt that here as well. Strictly speaking, this form cannot be valid for all time because it reaches zero in a finite
amount of time.} \\

{ For the EVJ setup} particles that remain on long timescales only cross Earth's orbit near the apex of their
eccentricity cycle, so that the encounter probability is drastically reduced and the time between encounters can become
of the order of the integration itself. Some evolution does occur due to infrequent, distant encounters with Earth
outside its Hill sphere, but the decline at late time has no innate scale, and thus it can be of the order of billions
of years. I discuss this in more detail at the end of this section. \\

Planetesimals that survived in the EV(M) case on high eccentricity orbits executing Lidov-Kozai cycles are no longer
there. With Jupiter the orbits of the Earth and Venus precess much faster than without the gas giant: without Jupiter
the precession eigenfrequencies associated with Venus and Earth are $g_2=1.04$~''/yr and $g_3=11.0$~''/yr, while with
Jupiter added they increase to $g_2=6.81$~''/yr and $g_3=16.6$~''/yr. The orbits of planetesimals will precess faster
as well, which breaks the Lidov-Kozai configuration seen in the EV case and now nodal crossings near a planet will
occur. { The relative high proportion of survivors with high inclinations is because these planetesimals have
very high encounter velocities, $U \sim 0.8$, and thus require many more encounters to be scattered into a sink.}\\

With the addition of Jupiter, there are several rapid rises in the cumulative distribution of $a_{\rm f}$ near the 5:1,
4:1 and 3:1 mean motion resonances with Jupiter, as well as a small bump near the 7:2 at 2.2~au. All of these resonances
lead to sungrazing orbits \citep{Tsiganis2002}. The cumulative distribution increases slowly for $a_{\rm f} \lesssim
1.8$~au because in this region removal is primarily by collision.\\

From this experiment it appears unlikely, if not impossible, to have a slow decline, on a timescale of 100~Myr or
longer, of a population of Venus- and Earth-crossing planetesimals because encounters with these planets will readily
scatter planetesimals into a jovian mean-motion resonance. { A potential dynamically cold population inside of
Venus may be long(er) lived.} In the absence of these sinks, as in the EV and EVM cases, a slow decline appears as a
natural outcome, but the addition of the jovian main motion resonances greatly speeds up planetesimals' demise.

\subsection{Earth, Venus, Mars, and Jupiter (EVMJ)}
With Mars added to the mix, the final fraction remaining at 1~Gyr (0.07\%) is much lower than in the EVJ case
(1.6\%) because long-lived particles that only cross Earth's orbit near the apex of their eccentricity cycle will
also experience close encounters with Mars until they diffuse to a region of phase space where more frequent
encounters with Earth occur. This shows that the effect of encounters with Mars only becomes visible on long
($>$100~Myr) timescales because it dislodges (meta-)stable objects and delivers them to Earth; indeed, Mars causes an
additional depletion of 80\%. The times scales of the survival function are very similar to the EVJ case, but the
coefficients $\alpha_i$ are different. Of the planetesimals that remain 67\% are long-lived Mars crossers, while the
other remaining planetesimals were Mars crossers that only recently became Earth crossers. The average number of
encounters with Venus, Earth and Mars are $2120^{+8310}_{-2110}$, $2610^{+8570}_{-2580}$ and $470^{+1460}_{-460}$, with
impact probabilities of 12\%, 8.5\% and 0.6\% respectively. Once again about 65\% are removed through sungrazing, and
about 8\% through encounters with Jupiter. The distribution of the semi-major axis at time of death is nearly identical
to that of the EVJ case (see Fig.~\ref{fig:afate}) and the median $\Delta x_{\rm tot}=0.14$~au$^{-1}$.

\subsection{Earth, Venus, Jupiter, and Saturn (EVJS)}
With the addition of Saturn two additional important sinks become available: the $\nu_5$ and $\nu_6$ secular
resonances. Without Saturn the orbit of Jupiter barely presses, so that the only secular resonances acting on the
planetesimals are those with the terrestrial planets, which are generally weak \citep{Gladman2000}. The gas giants
strongly perturb each other, creating two secular resonances that operate throughout the inner solar system.
Specifically the $\nu_5$ operates at high inclination and eccentricity for semi-major axis in the range of 1.25~au to
1.8~au \citep{MF1997,Gladman2000,Fenucci2023}, while the $\nu_6$ is near 2.05~au at low eccentricity/inclination
\citep{Farinella1994}, and at longer semi-major axis for higher eccentricity and inclination. It is also present at low
eccentricity and inclination for $a<1.5$~au \citep{MF1997}. The required amount of energy diffusion to reach a sink is
similar to the EVJ case so that the dynamical lifetime is comparable, if somewhat shorter. I mention in passing that
this case and the next, EVMJS, can be modelled very well with an \"{O}pik Monte Carlo code that includes the
appropriate sinks \citep{Gladman2000}. \\

Two lower incomplete gamma functions describe the decline for 800~Myr followed by a { log} afterwards. The fitted
timescales are $\tau_1 = 6.48$~Myr and $\tau_2 = 51.5$~Myr, even shorter than the EV(M)J cases, mostly because of the
addition of the $\nu_5$. The fraction remaining at 2~Gyr is about half of the EVJ case (0.78\% vs 1.4\% for EVJ). The
impact probabilities with Venus and Earth are 9\% and 6\%, the fraction of sungrazers is increased from 65\% to 76\%
and the average number of encounters are reduced to $1790^{+7210}_{-1780}$ and $2230^{+7870}_{-2210}$, respectively and
the median $\Delta x_{\rm tot}= 0.12$~au$^{-1}$; once again about 90 encounters with Jupiter are needed for those
planetesimals that venture close to the gas giant. \\

The distribution of the semi-major axis upon removal shown in Fig.~\ref{fig:afate} is substantially different from the
cases without Saturn. First, only 5\% of planetesimals become sungrazers in the 5:1, compared to 10\% without Saturn.
Second, the cumulative final semi-major axis distribution rises linearly when $1.25<a_{\rm f} < 1.8$~au. This is caused
by planetesimals being driven into the $\nu_5$ secular resonance, sometimes with the assistance of the nearby $\nu_2$
\citep{Gladman2000}. I confirmed this by comparing the fraction of planetesimals that died as sungrazers versus
collision for those with $a_{\rm f}<1.2$~au and those with $1.25<a_{\rm f} < 1.8$~au. Third, planetesimals whose final
semi-major axis is the region between 2.1~au and the 3:1 at 2.5~au end as sungrazers due to the $\nu_6$ secular
resonance at high inclination.

\subsection{Earth, Venus, Mars, Jupiter and Saturn (EVMJS)}
Adding Mars has the same effect as in the EVMJ case: it diffuses planetesimals stuck on temporary Earth-crossing orbits
so that the total fraction remaining after 500~Myr is only 0.3\% rather than after 2~Gyr, a reduction of about
70\% compared to the EVJS case. The collision probabilities are 8.5\%, 6.5\% and 0.5\%, while the mean number of
encounters are $1700^{+6830}_{-1690}$, $2140^{+7400}_{-2120}$ and $410^{+1310}_{-400}$ respectively. Once again 75\% of
planetesimals are lost to sungrazing and the fitting timescales are comparable to the EVJS case, but the coefficients
are different, leading to an overall greater amount of planetesimal removal. The cumulative distribution of the
semi-major axis upon death is very similar to the EVJS case.

\subsection{Mars and Jupiter, and Mars, Jupiter and Saturn (MJ and MJS)}
From the previous subsections it appears that adding Mars causes ongoing depletion of the planetesimals because orbits
parked outside Earth are at best meta-stable. However, the decline through Martian encounters is very slow. I wanted to
obtain a better estimate of what the timescale for such a decline would be, and how difficult or easy it is to keep
planetesimals near Mars before they become Earth crossers. I thus ran a set of simulations with only Mars and
Jupiter, and another one with Saturn added, and removed any planetesimals once they ventured closer than 1~au to the
Sun. \\

In the MJ simulation a planetesimal has on average $2850^{+7810}_{-2830}$ encounters with Mars before it is removed,
while with Saturn added this is decreased to $1900^{+5690}_{-1890}$. This is 1.5 to 2 times higher than in the EVM
simulations, but still only results in $\mathbb{E}[\Delta x_{\rm tot}] = 0.021$~au$^{-1}$, although the encounter
distribution has a long tail, and $\Delta x_{\rm tot}\sim 0.1 $~au$^{-1}$ was observed for some planetesimals. The
impact probability with Mars is 4\% in the MJ case and 2.7\% in the MJS case. These are substantially higher than in the
EVM case, though the initial conditions for these simulations are also different; here $1.3<q<1.7$~au in the beginning.
In both simulations 86\% to 95\% of planetesimals are removed because they have $r<1$~au. In the MJ case, the
timescales of the survival function are $\tau_1=23.1$~Myr and $\tau_2=265$~Myr, which results in a rather slow decline.
With Saturn added the timescales are $\tau_1=11.2$~Myr and $\tau_2=147$~Myr because of the added effect of the $\nu_5$
for particles with $a>1.2$~au. Incidentally the second timescale is of the same order as that found by
\citet{Michel2000} for the population of Mars crossers. These results suggest that Mars is capable of delivering
planetesimals to the Earth on a timescale of 150~Myr if there is a large fraction of planetesimals near Mars to begin
with.

\subsection{Earth, Venus, Jupiter/Mars and Earth, Venus, Jupiter, Saturn/Mars (EVJ/M and EVJS/M)}
These two sets of simulations have Venus, Earth, Mars, Jupiter and, in one set, Saturn included, but the initial
conditions are the same as those of the MJ and MJS simulations and form a supplement to these. The idea was to test
what the decay rate is when all planetesimals are initially only on Mars-crossing orbits, but when the other planets
are included. The survival functions are shown in Fig.~\ref{fig:decayall}. For the EVJ/M case $\tau_1=47$~Myr and
$\tau_2=290$~Myr, implying a slow decline. The fit for the EVJS/M case is not well represented by two lower incomplete
gamma functions, even though the $-\ln(t)$ decay after 1~Gyr is robust. Instead, the survival function in the EVJS/M
case for the first 500~Myr is well represented by a stretched exponential, with power index $\beta=0.95$ and e-folding
timescale $\tau=110$~Myr; in other words, it is almost purely exponential in the beginning. { It is not clear to me
why the survival function for this case is different. Inspection of Fig.~\ref{fig:afate} shows that the role of the
$\nu_5$ secular resonance is inferior in removing planetesimals than in the EVJS and EVMJS sets, consistent with the
conclusion from \citet{Gladman2000} that the $\nu_5$ is only important for planetesimals inside 1.8~au. Instead, for the
EVJS/M set more planetesimals are removed via the $\nu_6$.} The number of encounters with the three inner planets for
EVJ/M are $1500^{+6670}_{-1500}$, $2220^{+7260}_{-2200}$ and $2780^{+6470}_{-2700}$; for EVJS/M these are reduced to
$1330^{+5720}_{-1320}$, $2140^{+6950}_{-2110}$ and $2190^{+5040}_{-2130}$, suggesting that in both scenarios the initial
decline is due to planetesimals being pushed to Earth-crossing orbits from secular cycles, followed by a steady drip as
Mars nudges the remaining planetesimals into the 5:1, $\nu_6$ or onto Earth-crossing orbits. This test setup confirms
the suggestion of \citet{Brasser2025b} that a population of planetesimals near Mars could produce a slow decline; an
initial high number of Earth crossers is unable to do so.

\subsection{ABI, DD and GT: Extension and RMVS3}
\begin{figure}
\centering
\resizebox{\hsize}{!}{\includegraphics{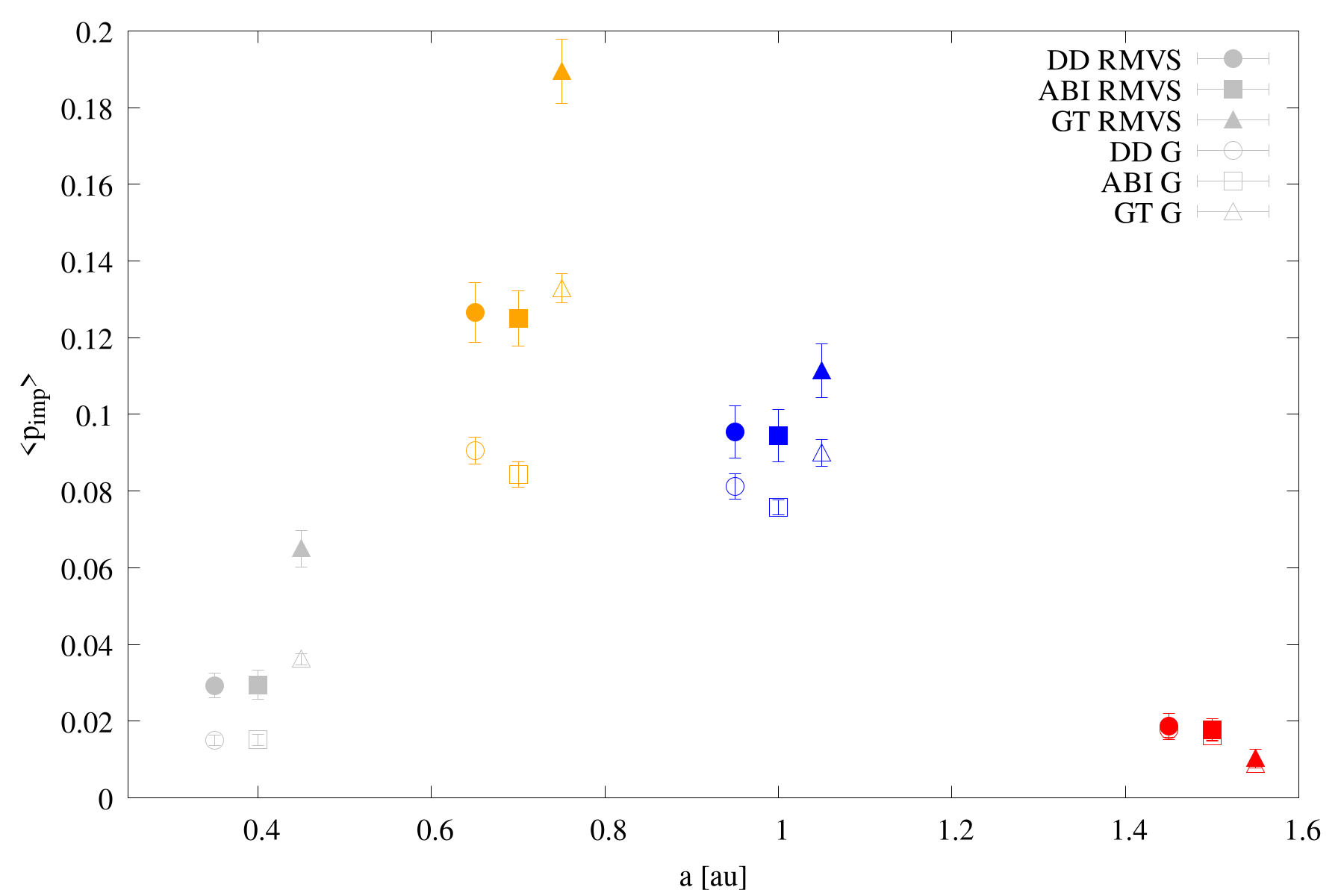}}
\caption{\label{fig:pimp}Impact probabilities for GT, ABI and DD. Genga values are in general lower and are more
trustworthy because planetesimals are really stopped when the distance is equal to the sum of their radii.}
\end{figure}

\begin{figure}
\centering
\resizebox{\hsize}{!}{\includegraphics{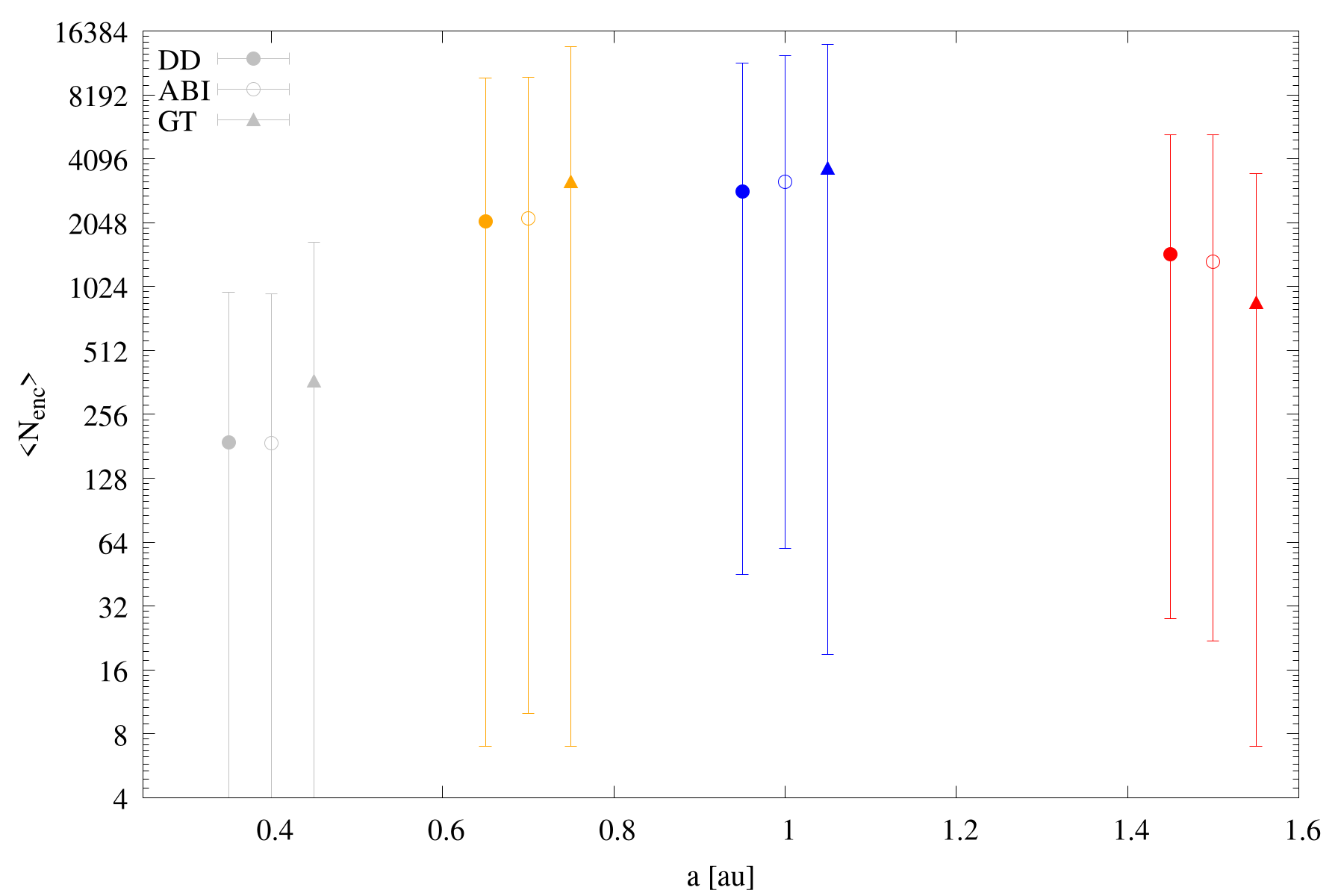}}
\caption{\label{fig:encmvem}Encounters with the terrestrial planets for GT, ABI and DD.}
\end{figure}

The initial conditions of \citet{Brasser2025b} have been rerun with SWIFT RMVS3 to determine how the planetsimals died
because Genga cannot handle close encounters with the Sun \citep{GrimmStadel2014}. In Fig.~\ref{fig:pimp} I plot the
impact probabilities with the terrestrial planets for the different simulations with both RMVS3 and Genga; the error
bars show $2\sigma$ range. As expected Venus and the Earth are struck much more often than Mercury and Mars, and the
average loss to collisions is about 27\%. For all sets of simulations I obtain more impacts with RMVS3 than with Genga,
with the difference being sometimes as much as a factor of two. It is not clear to me what causes this difference, and
I did not investigate it further. I only mention here that Genga handles close encounters between planetesimals and
planets differently, and more accurately, from RMVS3, and if the time step in RMVS3 is large enough uncertainties can
occur during close encounters \citep{LevisonDuncan1994,MV1996}. \\

\begin{table}
    \caption{Fitting constants for lower incomplete gamma functions.}
    \begin{tabular}{l|lcccc}
Model& $\alpha_1,\,\tau_1$ & $\alpha_2,\,\tau_2$ & $p,\,q$\\ \hline
     EV & 0.353, 40.4 & 0.594, 213 & -\\
     EVM & 0.431, 52.6 & 0.526, 294 & -\\
     EVJ &  0.493, 9.50 & 0.405, 64.1 & 0.00186, 0.074 \\
     EVMJ & 0.543, 7.62 & 0.456, 66.2 & - \\
     EVJS & 0.536, 8.60 & 0.364, 54.8& 0.00137, 0.081 \\
     EVMJS &0.592, 6.63 & 0.406, 57.3 & - \\
     MJ & 0.493, 23.1 & 0.463, 265 & - \\
     MJS &0.499, 11.7 & 0.490, 148 & - \\
     EVJ/M &10.450, 46.8 & 0.522, 291 & - \\
     EVJS/M & 0.371, 31.9 & 0.639, 203 & 0.00532, 0.047 \\ \hline
     ABI & 0.472, 26.0 & 0.482, 161 & 0.00315, 0.065 \\
     DD &0.427, 28.6 & 0.448, 169 & 0.00496, 0.056\\
     GT &0.467, 9.82 & 0.527, 81.2 & -
    \end{tabular}
    \tablefoot{Time scales come from Genga simulations and time unit is in Myr. }
    \label{tab:chronfit}
\end{table}

\begin{table}
    \caption{Planetesimal endstates.}
    \begin{tabular}{l|lc}
Model&  $p_{\rm imp}$ (\%) & $p_{\rm Sun + ej}$ (\%) \\ \hline
     EV &31, 25, - & 28\\
     EVM & 31, 24, 2.3 & 27 \\
     EVJ & 14, 9.5, - & 73  \\
     EVMJ & 14, 9.3, 0.7& 74 \\
     EVJS &11, 7.6, -& 79 \\
     EVMJS &11, 8.0, 0.6& 79 \\
     MJ &- , - , 4.0& 87 \\
     MJS &-, -, 2.7& 95 \\
     EVJ/M &10, 8.4, 4.5 & 69 \\
     EVJS/M & 8.9, 8.4, 3.9 & 76 \\ \hline
     ABI & 2.9, 13, 9.4, 1.8 & 71 \\
     DD &2.9, 13, 9.5, 1.9& 68 \\
     GT &6.4, 19, 11, 1.0 & 60
    \end{tabular}
    \tablefoot{Removal probabilities are from RMVS3 after 500~Myr (1 Gyr for GT, 2 Gyr for ABI and DD) because of the
closer inner cutoff radius than Genga. }
    \label{tab:endstates}

\end{table}

In Fig.~\ref{fig:encmvem} I show the average number of encounters per planetesimal with each of the terrestrial
planets; the error bars show the $2\sigma$ range. As in the previous sections with fewer planets, most planetesimals
have thousands of encounters with Venus and Earth, and much fewer with Mars and Mercury. The GT case has about
$3180^{+10700}_{-3170}$ encounters with Venus, about 50\% more than ABI and DD (each about $2100^{+7700}_{-2000}$),
while the latter two have twice as many encounters with Mars (about $1400^{+4000}_{-1400}$) as GT
($850^{+2600}_{-840}$); for Earth the values for all three sets are $3680^{+10500}_{-3650}$ (GT),
$3160^{+9400}_{-3100}$ (ABI) and $2880^{+8710}_{-2840}$ (DD). This implies that for Earth encounters $\mathbb{E}[\Delta
x] = 0.22$~au$^{-1}$ and for Venus encounters it is comparable, while for Mars it is a factor of 15 less. The median
total energy changes for the three sets are 0.15~au$^{-1}$ for ABI and DD, and 0.20~au$^{-1}$ for GT. This
median cumulative change in orbital energy is sufficient to reach the $\nu_6$ from an initial semi-major axis near
1.5~au. Given the initial semi-major axis and perihelion distributions in Fig.~\ref{fig:tpinit}, it is not surprising
that planetesimals in the GT case have more encounters with Venus: on average their $\Delta x$ to reach a major sink is
larger than that for the ABI and DD cases. The much greater number of encounters with Mars in the DD case versus GT is
also explained by the initial perihelion distribution. \\

\begin{figure}
\centering
\resizebox{\hsize}{!}{\includegraphics{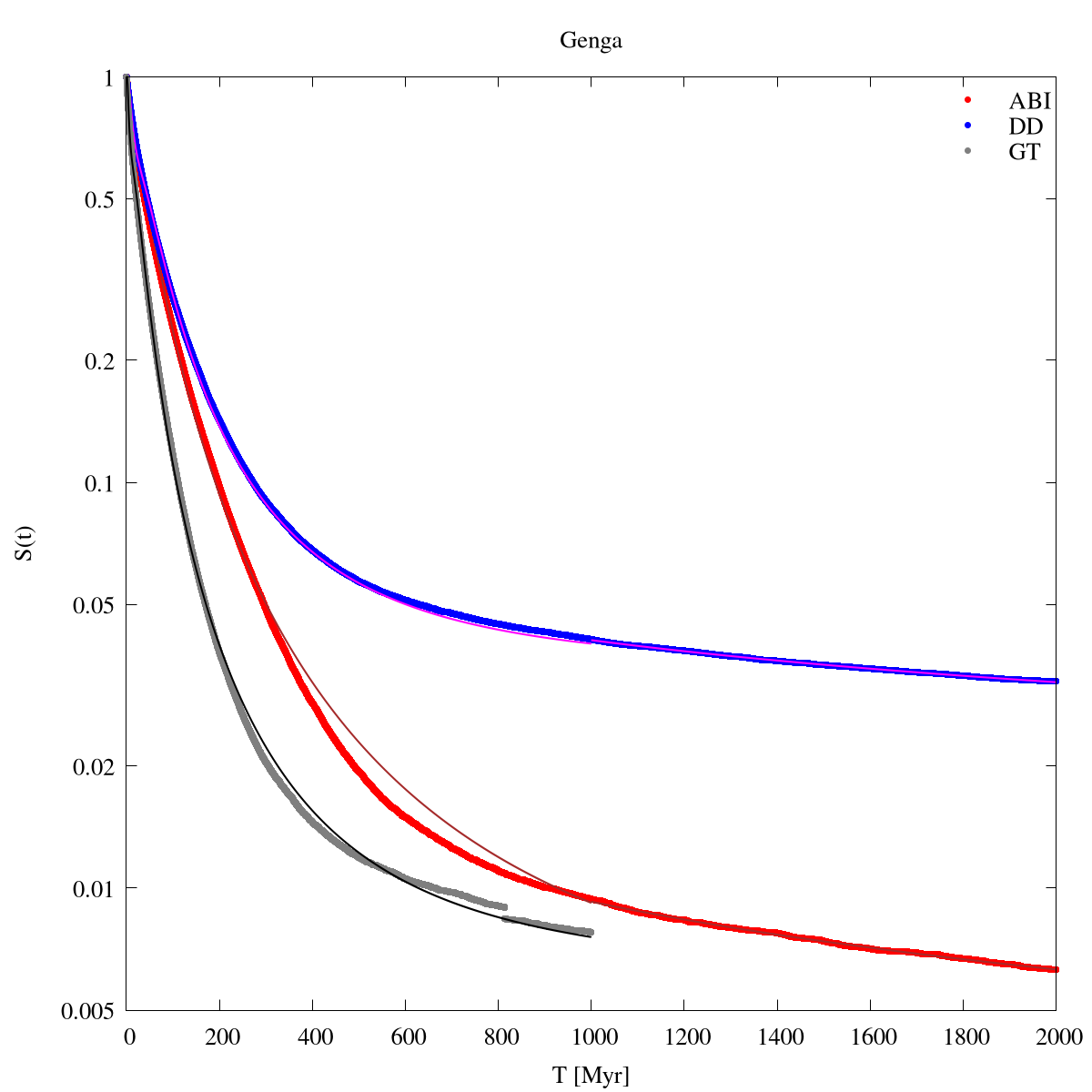}}
\caption{\label{fig:decayallg}Survival function for GT, ABI and DD from Genga.}
\end{figure}

In Fig.~\ref{fig:decayallg} I show the survival function for all three cases. It is clear that the GT case declines the
fastest, and the DD the slowest. Even though planetesimals in the GT case have on average the shortest initial
semi-major axis, they also have the highest fraction of Earth and Venus crossers, suggesting that the initial fast
decline seen in all simulations is caused by encounters with Venus and Earth pushing particles into (nearby) sinks, and
that any reservoirs that could be long-term stable are sparsely populated (which is not true for the DD case). Each
decay curve has been fit with two lower incomplete gamma functions up to about 600-1000~Myr, followed by a { log}
for ABI and DD. The fitting constants are shown in Table~\ref{tab:chronfit}. \\

For the GT case the values of both $\tau_1$ and $\tau_2$ are comparable to that computed in Section~\ref{sec:theory}
for Venus and Earth scattering with Jupiter included. For the ABI and DD cases the decay timescales are a factor of two
longer. I attribute this difference to the initial conditions. First, the initial semi-major axis distribution of the
planetesimals for the GT case is wider than with the ABI and DD cases, so that a higher fraction is initially
closer to the $\nu_6$ secular resonance, and the 3:1 mean-motion resonance. Second, due to the initially higher
eccentricity of planetesimals in the GT case (70\% begin as Earth crossers) they are closer to the $\nu_5$ secular
resonance, which is known to be major source of sungrazers. They usually arrive there via passage through the $\nu_2$
\citep{Gladman2000}. \\

\begin{figure}
\resizebox{\hsize}{!}{\includegraphics{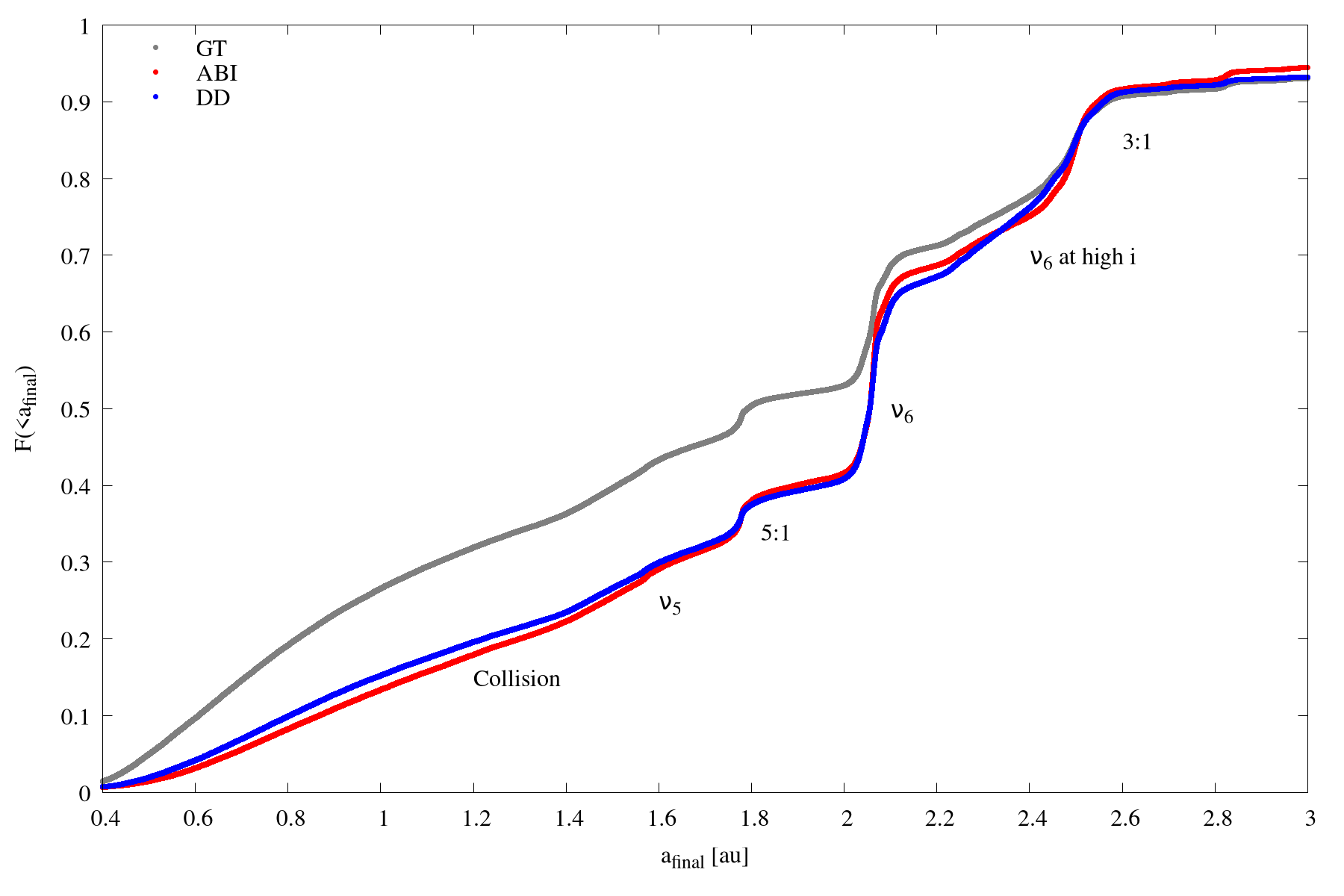}}
\caption{Semi-major axis at time of death with RMVS3 for GT, ABI and DD simulations. The major sinks are labelled.}
\label{fig:afategtabidd}
\end{figure}

I plot the cumulative final semi-major axis of discarded planetesimals from the RMVS3 simulations in
Fig.~\ref{fig:afategtabidd}. Once again I have marked the corresponding sinks: the 3:1 near 2.5~au, the $\nu_6$ near
2.05~au, the 5:1 near 1.79~au, as well as the $\nu_5$ which acts when $a>1.4$~au; closer than this the primary mode of
elimination is by collision. I ascertain this fact by stating that planetesimals that have $1.4<a_{\rm f}<1.8$~au
primarily (67\%) end as sungrazers while those with $a_{\rm f}<1.4$~au primarily ($>80\%$) are removed by collision.

\subsection{What kind of diffusion?}
\begin{figure}
\resizebox{\hsize}{!}{\includegraphics{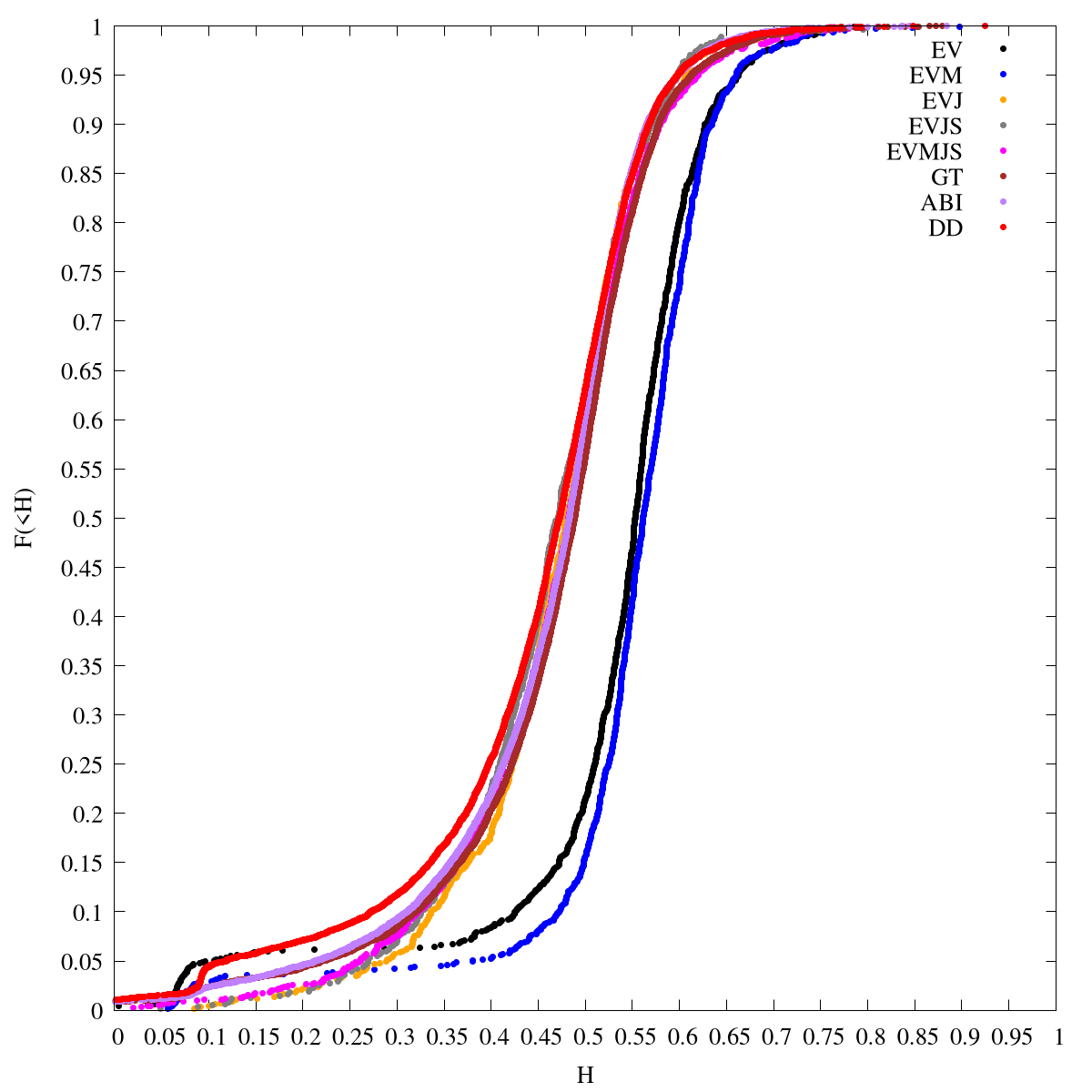}}
\caption{Cumulative distribution of the Hurst exponent for several different simulation sets. Data from Genga was used.}
\label{fig:cumh}
\end{figure}

I have computed the Hurst exponent for all particles of one simulation for several sets of simulations using six time
intervals. The cumulative distributions for these sets are shown in Fig.~\ref{fig:cumh}. It is clear that there are two
groups of behaviour. The first are the EV and EVM cases, for which the median value is about 0.54 and where about 5\%
of the planetesimals have $H \sim 0.07$. The second group are all cases that have at least one gas giant in them, for
which the median value clusters around 0.45, and the DD case also has a subset of planetesimals for which $H \sim
0.08$. All distributions with a gas giant have a long tail for low values of $H$ for planetesimals that are
either having many weak encounters with Mars, or that are on meta-stable orbits outside of Mars. For the EV and EVM
cases the distribution is narrowly spread around 0.54, with the low $H$ cluster being the Lidov-Kozai librators {
that experience almost no evolution in their orbital energy. For other planetary configurations the cluster near $H
\sim 0.07$ results from planetesimals that are either long-term stable until they are dislodged from their stable niche
by an encounter with Mars followed by encounters with Earth and Venus, or they are being scattered by Mars for a very
long time before being passed to Earth and Venus. Once the planetesimal reaches Earth and Venus the orbital energy
evolution proceeds more rapidly. In both cases the low value of $H$ is due to most search windows showing no change in
energy until the very end, so that the average energy change over all windows tends to zero.} The mean value for all
groups is close enough to 0.5 to argue that most planetesimals can be considered as undergoing ordinary diffusion
rather than strongly anomalous diffusion. A more detailed discussion on the Hurst exponent of the planetesimals is
beyond the scope of this work, but can be found in \citet{BaileyMalhotra2009}.

\section{Discussion and conclusions}
In \citet{Brasser2025b} I fitted the survival function of the GT, ABI and DD cases with a { hyperexponential
distribution} with different time scales, and I gave suggestions for what the origin of each of the fitted timescales
were. In increasing order, $\tau_1$ was suggested to arise from high-eccentricity Earth crossers and planetesimals
caught in or initially close to the $\nu_6$ secular resonance, $\tau_2$ was caused by repeated encounters with Venus
and Earth driving planetesimals to a major sungrazing sink, $\tau_3$ was likely caused by Mars crossers needing a long
time to reach a sink, and $\tau_4$ was due to objects leaking in from beyond Mars due to chaotic diffusion
\citep{NesvornyMorbidelli1998,MorbidelliNesvorny1999}. The high-eccentricity Earth crossers that are rapidly
removed were already near the $\nu_5$ secular resonance and a few encounters nudged them in to it. \\

Even though the above exponential partitioning of the time scales makes sense intuitively, they arose primarily as a
means to quantify a survival function that is the result of extremely complex dynamics involving encounters with many
planets and having many sinks. Instead, I have made an attempt to tie the survival function to the architecture of the
system and the dynamical and physical processes therein. The fits with lower incomplete gamma functions { show that
this approach works most of the time and the time scales so obtained can be tied to, or argued to arise from, two main
populations of planets doing the scattering: Venus and Earth as one, and Mars as the other.} \\

{ At late times, after 0.5 to 1 Gyr, there remains a long-term meta-stable population of planetesimals beyond Mars
that is slowly decreasing due to its members diffusing to planet-crossing orbits. Their removal can be
modelled with a logarithmic form, although linear and exponential forms are also valid. A survival function declining
as $-\ln(t)$ has a probability distribution of decay rates $\lambda$ that is $f(\lambda) \propto \lambda^{-1}{\rm
e}^{-\lambda}$ per the Frullani integral, so the problem is scale-free and uniform per logarithmic interval of
$\lambda$. Strictly speaking, however, it is not a proper distribution of decay rates because it's undefined when
$\lambda=0$.} The slow decline at late times implies that the survival function is akin to that of a (CTRW) with
broadly-distributed waiting times, indicative of extremely slow relaxation or transport \citep{Metzler2000}. { Such
systems usually exhibit a power law decline, typically $S(t) \propto t^{-\beta}$ with $\beta \sim 1$
\citep{Karney1983}, for which the distribution of decay rates is the gamma distribution $f(\lambda) \propto
\lambda^{\beta -1}{\rm e}^{-\lambda}$. It is not yet clear what the distribution of relaxation times is.} \\

What do these results mean for late accretion as a whole, and the impact chronology onto the Moon and Mars
specifically? { Apart from EVJS/M, no distribution of initial conditions that I considered here has an exponential
decline of the survival function for approximately 1~Gyr with an e-folding time of about 150~Myr akin to the Neukum and
Werner impact chronologies \citep{Neukum2001,Werner2023}. The reason is due to the many sinks in the problem: the
total required amount of energy change for elimination is $\Delta x \ll x$. Scattering of planetesimals by the Earth
and Venus pushes them to said nearby sinks on a time scale $O(10)$~Myr rather than $O(100)$~Myr. Furthermore,} as I
showed in \citet{Brasser2025b} the survival function and the impact chronology onto the terrestrial planets are not
identical. At first they appear to follow each other, but they show divergence at late times. The difference lies in
that impacts onto the planets record death times of planetesimals due to a specific event, in other words: impacts (and
ejections) are a part of the survival function conditioned on planetesimals eventually dying during the simulation time.
Impacts result in a {conditional distribution}, because I am only tabulating planetesimals that died through impact,
which is a biased subset of the entire population. In mathematical notation this would be $S_{\rm imp}(t) = P(T > t \mid
T \leq T_{\rm max})$, where $P$ is a probability, $T$ the survival time and $T_{\rm max}$ is the simulation time. When
the whole population is considered, including survivors as censored observations, I am estimating the unconditional
survival function of the entire population, in other words $S(t) = P(T > t)$. \\

Is this difference in temporal evolution between the survival function and impacts due to inadequate sampling? In
Appendix~\ref{sec:highn} I show the uncertainty interval for the survival function for the ABI case using the
Kaplan-Meier estimate. For $N=8192$ the uncertainty in the survival function after 2~Gyr is already a factor of two,
partially due to the long time intervals between planetesimal deaths. For impacts onto the planets, which occur
1\%-10\% of the time for Mars and Earth, the data is extremely sparse at late times, and the uncertainty interval in
the chronology function is two orders of magnitude for both planets, even when combining the output from all
simulations together ($N=131072$).\\

What, then, is to be done in the future? The above discussion suggests that obtaining an accurate impact chronology
onto the Earth and Mars requires a much greater initial number of planetesimals -- reducing the uncertainty to a single
order of magnitude requires $N \sim 10^6$ -- or that some form of planetesimal cloning be employed (which has its own
share of problems). { Without resorting to cloning, starting with a million particles or more would be ideal, with
each simulation also having a high initial number of planetesimals ($N\geq 32768$).} Even so, the divergence between
the impact chronology and the survival function remains, not because of inadequate sampling, but because they measure
different things. Ultimately, then, reconstructing the lunar and martian crater chronologies cannot be done by using
the survival function as a proxy, but needs to be computed separately. The GT, ABI and DD simulations used here took
90-240~d on AMD EPYC 7H12/7763 CPUs using 4 threads. I am uncertain whether running more low-$N$ simulations to
increase the total number of planetesimals is preferable over running fewer high-$N$ simulations. In aggregate the
uncertainties in the survival function and impact chronology is low, but individually the uncertainties are an order of
magnitude. When computing decay or impact {rates}, however, large uncertainties cannot be overcome because at late
times the number of planetesimals declining over a time interval will be comparable to the number remaining
\citep{Brasser2025c}, and the need for high initial $N$ cannot be avoided unless some form of cloning is employed.
Last, to reproduce the slow impact rate onto the Moon and Mars requires a low initial number of Earth-crossers in the
population. This would tip the scales towards the DD model, but therein the fraction of planetesimals remaining is too
large compared to the current solar system, partially due to the initial conditions employed. Including the Yarkovsky
drift could remove these planetesimals on long time scales, but the computational overhead in Genga is $\sim 50$\% on
CPU and $\sim 33$\% on GPU, making the simulations extremely challenging numerically. Simulations beginning with
synthetic initial conditions from the underlying planetesimal distributions of the ABI and DD models with a low number
of Earth crossers are ongoing.

\begin{acknowledgements}
I am grateful to an anonymous reviewer for constructive feedback. I acknowledge EuroHPC Joint Undertaking for awarding
the project EHPC-REG-2024R01-093 access to Vega at IZUM, Slovenia. I also acknowledge the Digital Government
Development and Project Management Ltd. for awarding me access to the Komondor HPC facility in Hungary. I further
acknowledge access to the Olivia HPC provided by Sigma2 -- the National Infrastructure for High-Performance Computing
and Data Storage in Norway. This study is supported by the Research Council of Norway through its Centres of Excellence
funding scheme, project No. 332523 PHAB. GENGA can be obtained from \url{https://bitbucket.org/sigrimm/genga/}. LLM
usage declaration: I queried Claude Haiku 4.5 about survival analysis through the DuckAI anonymisation service of
DuckDuckGo.
\end{acknowledgements}

\bibliographystyle{aa}
\bibliography{aa63552-26}

\begin{thebibliography}{68}
\expandafter\ifx\csname natexlab\endcsname\relax\def\natexlab#1{#1}\fi

\bibitem[{{Arnold}(1965)}]{Arnold1965}
{Arnold}, J.~R. 1965, \apj, 141, 1536

\bibitem[{{Bailey} \& {Malhotra}(2009)}]{BaileyMalhotra2009}
{Bailey}, B.~L. \& {Malhotra}, R. 2009, \icarus, 203, 155

\bibitem[{{Bottke} {et~al.}(2007){Bottke}, {Levison}, {Nesvorn{\'y}}, \&
  {Dones}}]{Bottke2007}
{Bottke}, W.~F., {Levison}, H.~F., {Nesvorn{\'y}}, D., \& {Dones}, L. 2007,
  \icarus, 190, 203

\bibitem[{{Bottke} {et~al.}(2002){Bottke}, {Morbidelli}, {Jedicke}, {Petit},
  {Levison}, {Michel}, \& {Metcalfe}}]{Bottke2002}
{Bottke}, W.~F., {Morbidelli}, A., {Jedicke}, R., {et~al.} 2002, Icarus, 156,
  399

\bibitem[{{Bottke} {et~al.}(2012){Bottke}, {Vokrouhlick{\'y}}, {Minton},
  {Nesvorn{\'y}}, {Morbidelli}, {Brasser}, {Simonson}, \&
  {Levison}}]{Bottke2012}
{Bottke}, W.~F., {Vokrouhlick{\'y}}, D., {Minton}, D., {et~al.} 2012, \nat,
  485, 78

\bibitem[{{Brasser}(2025{\natexlab{a}})}]{Brasser2025b}
{Brasser}, R. 2025{\natexlab{a}}, \aap, 701, A108

\bibitem[{{Brasser}(2025{\natexlab{b}})}]{Brasser2025a}
{Brasser}, R. 2025{\natexlab{b}}, \aap, 694, A318

\bibitem[{{Brasser} {et~al.}(2020){Brasser}, {Werner}, \&
  {Mojzsis}}]{Brasser2020}
{Brasser}, R., {Werner}, S.~C., \& {Mojzsis}, S.~J. 2020, \icarus, 338, 113514

\bibitem[{{Brasser} {et~al.}(2025){Brasser}, {Wong}, \&
  {Werner}}]{Brasser2025c}
{Brasser}, R., {Wong}, E.~W., \& {Werner}, S.~C. 2025, \aap, 695, A276

\bibitem[{{Carusi} {et~al.}(1987){Carusi}, {Kresak}, {Perozzi}, \&
  {Valsecchi}}]{Carusi1987}
{Carusi}, A., {Kresak}, L., {Perozzi}, E., \& {Valsecchi}, G.~B. 1987, \aap,
  187, 899

\bibitem[{{Chambers}(1995)}]{Chambers1995}
{Chambers}, J.~E. 1995, \icarus, 114, 372

\bibitem[{{Chambers}(1999)}]{Chambers1999}
{Chambers}, J.~E. 1999, \mnras, 304, 793

\bibitem[{Davidson-Pilon(2019)}]{Davidson-Pilon2019}
Davidson-Pilon, C. 2019, Journal of Open Source Software, 4, 1317

\bibitem[{{Day} {et~al.}(2012){Day}, {Walker}, {Qin}, \& {Rumble}}]{Day2012}
{Day}, J. M.~D., {Walker}, R.~J., {Qin}, L., \& {Rumble}, III, D. 2012, Nature
  Geoscience, 5, 614

\bibitem[{{Dobrovolskis} {et~al.}(2007){Dobrovolskis}, {Alvarellos}, \&
  {Lissauer}}]{Dobrovolskis2007}
{Dobrovolskis}, A.~R., {Alvarellos}, J.~L., \& {Lissauer}, J.~J. 2007, \icarus,
  188, 481

\bibitem[{{Dones} {et~al.}(1999){Dones}, {Gladman}, {Melosh}, {Tonks},
  {Levison}, \& {Duncan}}]{Dones1999}
{Dones}, L., {Gladman}, B., {Melosh}, H.~J., {et~al.} 1999, \icarus, 142, 509

\bibitem[{{Duncan} {et~al.}(1987){Duncan}, {Quinn}, \& {Tremaine}}]{Duncan1987}
{Duncan}, M., {Quinn}, T., \& {Tremaine}, S. 1987, \aj, 94, 1330

\bibitem[{{Farinella} {et~al.}(1994){Farinella}, {Froeschle}, {Froeschle},
  {Gonczi}, {Hahn}, {Morbidelli}, \& {Valsecchi}}]{Farinella1994}
{Farinella}, P., {Froeschle}, C., {Froeschle}, C., {et~al.} 1994, \nat, 371,
  315

\bibitem[{{Farinella} \& {Vokrouhlick{\'y}}(1999)}]{FV1999}
{Farinella}, P. \& {Vokrouhlick{\'y}}, D. 1999, Science, 283, 1507

\bibitem[{{Farinella} {et~al.}(1998){Farinella}, {Vokrouhlick{\'y}}, \&
  {Hartmann}}]{Farinella1998}
{Farinella}, P., {Vokrouhlick{\'y}}, D., \& {Hartmann}, W.~K. 1998, \icarus,
  132, 378

\bibitem[{{Fenucci} {et~al.}(2023){Fenucci}, {Gronchi}, \&
  {Novakovi{\'c}}}]{Fenucci2023}
{Fenucci}, M., {Gronchi}, G.~F., \& {Novakovi{\'c}}, B. 2023, \aap, 672, A39

\bibitem[{{Fern{\'a}ndez} \& {Helal}(2023)}]{FernandezHelal2023}
{Fern{\'a}ndez}, J.~A. \& {Helal}, M. 2023, \icarus, 394, 115398

\bibitem[{{Gallardo}(2006)}]{Gallardo2006}
{Gallardo}, T. 2006, \icarus, 184, 29

\bibitem[{{Gladman} {et~al.}(2000){Gladman}, {Michel}, \&
  {Froeschl{\'e}}}]{Gladman2000}
{Gladman}, B., {Michel}, P., \& {Froeschl{\'e}}, C. 2000, \icarus, 146, 176

\bibitem[{{Gladman} {et~al.}(1997){Gladman}, {Migliorini}, {Morbidelli},
  {Zappala}, {Michel}, {Cellino}, {Froeschle}, {Levison}, {Bailey}, \&
  {Duncan}}]{Gladman1997}
{Gladman}, B.~J., {Migliorini}, F., {Morbidelli}, A., {et~al.} 1997, Science,
  277, 197

\bibitem[{{Gomes} {et~al.}(2005){Gomes}, {Levison}, {Tsiganis}, \&
  {Morbidelli}}]{Gomes2005}
{Gomes}, R., {Levison}, H.~F., {Tsiganis}, K., \& {Morbidelli}, A. 2005, \nat,
  435, 466

\bibitem[{{Granvik} {et~al.}(2018){Granvik}, {Morbidelli}, {Jedicke}, {Bolin},
  {Bottke}, {Beshore}, {Vokrouhlick{\'y}}, {Nesvorn{\'y}}, \&
  {Michel}}]{Granvik2018}
{Granvik}, M., {Morbidelli}, A., {Jedicke}, R., {et~al.} 2018, \icarus, 312,
  181

\bibitem[{Greenwood(1926)}]{Greenwood1926}
Greenwood, M. 1926, Reports on Public Health and Medical Subjects, 33, 1

\bibitem[{{Grimm} \& {Stadel}(2014)}]{GrimmStadel2014}
{Grimm}, S.~L. \& {Stadel}, J.~G. 2014, \apj, 796, 23

\bibitem[{{Grimm} {et~al.}(2022){Grimm}, {Stadel}, {Brasser}, {Meier}, \&
  {Mordasini}}]{Grimm2022}
{Grimm}, S.~L., {Stadel}, J.~G., {Brasser}, R., {Meier}, M. M.~M., \&
  {Mordasini}, C. 2022, \apj, 932, 124

\bibitem[{{Hadden} \& {Tremaine}(2024)}]{HT2024}
{Hadden}, S. \& {Tremaine}, S. 2024, \mnras, 527, 3054

\bibitem[{{Hansen}(2009)}]{Hansen2009}
{Hansen}, B. M.~S. 2009, \apj, 703, 1131

\bibitem[{{Holman} \& {Wisdom}(1993)}]{HolmanWisdom1993}
{Holman}, M.~J. \& {Wisdom}, J. 1993, \aj, 105, 1987

\bibitem[{{Izidoro} {et~al.}(2014){Izidoro}, {Haghighipour}, {Winter}, \&
  {Tsuchida}}]{Izidoro2014}
{Izidoro}, A., {Haghighipour}, N., {Winter}, O.~C., \& {Tsuchida}, M. 2014,
  \apj, 782, 31

\bibitem[{Kaplan \& Meier(1958)}]{KaplanMeier1958}
Kaplan, E.~L. \& Meier, P. 1958, Journal of the American Statistical
  Association, 53, 457

\bibitem[{Karney(1983)}]{Karney1983}
Karney, C.~F. 1983, Physica D: Nonlinear Phenomena, 8, 360

\bibitem[{{Kozai}(1962)}]{Kozai1962}
{Kozai}, Y. 1962, \aj, 67, 591

\bibitem[{{Levison} \& {Duncan}(1994)}]{LevisonDuncan1994}
{Levison}, H.~F. \& {Duncan}, M.~J. 1994, \icarus, 108, 18

\bibitem[{{Lidov}(1962)}]{Lidov1962}
{Lidov}, M.~L. 1962, \planss, 9, 719

\bibitem[{{Metzler} \& {Klafter}(2000)}]{Metzler2000}
{Metzler}, R. \& {Klafter}, J. 2000, \physrep, 339, 1

\bibitem[{{Michel} \& {Froeschl{\'e}}(1997)}]{MF1997}
{Michel}, P. \& {Froeschl{\'e}}, C. 1997, \icarus, 128, 230

\bibitem[{{Michel} {et~al.}(1996){Michel}, {Froeschl{\'e}}, \&
  {Farinella}}]{Michel1996}
{Michel}, P., {Froeschl{\'e}}, C., \& {Farinella}, P. 1996, Earth Moon and
  Planets, 72, 151

\bibitem[{{Michel} {et~al.}(2000){Michel}, {Migliorini}, {Morbidelli}, \&
  {Zappal{\`a}}}]{Michel2000}
{Michel}, P., {Migliorini}, F., {Morbidelli}, A., \& {Zappal{\`a}}, V. 2000,
  \icarus, 145, 332

\bibitem[{{Michel} \& {Thomas}(1996)}]{MT1996}
{Michel}, P. \& {Thomas}, F. 1996, \aap, 307, 310

\bibitem[{{Michel} \& {Valsecchi}(1996)}]{MV1996}
{Michel}, P. \& {Valsecchi}, G.~B. 1996, Celestial Mechanics and Dynamical
  Astronomy, 65, 355

\bibitem[{{Migliorini} {et~al.}(1998){Migliorini}, {Michel}, {Morbidelli},
  {Nesvorny}, \& {Zappala}}]{Migliorini1998}
{Migliorini}, F., {Michel}, P., {Morbidelli}, A., {Nesvorny}, D., \& {Zappala},
  V. 1998, Science, 281, 2022

\bibitem[{{Minton} \& {Malhotra}(2010)}]{MintonMalhotra2010}
{Minton}, D.~A. \& {Malhotra}, R. 2010, \icarus, 207, 744

\bibitem[{{Morbidelli} \& {Gladman}(1998)}]{MorbidelliGladman1998}
{Morbidelli}, A. \& {Gladman}, B. 1998, \maps, 33, 999

\bibitem[{{Morbidelli} \& {Nesvorn{\'y}}(1999)}]{MorbidelliNesvorny1999}
{Morbidelli}, A. \& {Nesvorn{\'y}}, D. 1999, \icarus, 139, 295

\bibitem[{{Morbidelli} {et~al.}(2018){Morbidelli}, {Nesvorn{\'y}}, {Laurenz},
  {Marchi}, {Rubie}, {Elkins-Tanton}, {Wieczorek}, \&
  {Jacobson}}]{Morbidelli2018}
{Morbidelli}, A., {Nesvorn{\'y}}, D., {Laurenz}, V., {et~al.} 2018, Icarus,
  305, 262

\bibitem[{{Nesvorn{\'y}} {et~al.}(2023){Nesvorn{\'y}}, {Dones}, {De Pr{\'a}},
  {Womack}, \& {Zahnle}}]{Nesvorny2023}
{Nesvorn{\'y}}, D., {Dones}, L., {De Pr{\'a}}, M., {Womack}, M., \& {Zahnle},
  K.~J. 2023, The Planetary Science Journal, 4, 139

\bibitem[{{Nesvorn{\'y}} \& {Morbidelli}(1998)}]{NesvornyMorbidelli1998}
{Nesvorn{\'y}}, D. \& {Morbidelli}, A. 1998, \aj, 116, 3029

\bibitem[{{Nesvorn{\'y}} {et~al.}(2017){Nesvorn{\'y}}, {Roig}, \&
  {Bottke}}]{Nesvorny2017a}
{Nesvorn{\'y}}, D., {Roig}, F., \& {Bottke}, W.~F. 2017, \aj, 153, 103

\bibitem[{{Nesvorn{\'y}} {et~al.}(2022){Nesvorn{\'y}}, {Roig},
  {Vokrouhlick{\'y}}, {Bottke}, {Marchi}, {Morbidelli}, \&
  {Deienno}}]{Nesvorny2022}
{Nesvorn{\'y}}, D., {Roig}, F.~V., {Vokrouhlick{\'y}}, D., {et~al.} 2022,
  \apjl, 941, L9

\bibitem[{{Neukum} {et~al.}(2001){Neukum}, {Ivanov}, \&
  {Hartmann}}]{Neukum2001}
{Neukum}, G., {Ivanov}, B.~A., \& {Hartmann}, W.~K. 2001, \ssr, 96, 55

\bibitem[{{{\"O}pik}(1951)}]{Opik1951}
{{\"O}pik}, E.~J. 1951, Pattern Recognition and Image Analysis, 54, 165

\bibitem[{{Thomas} \& {Morbidelli}(1996)}]{TM1996}
{Thomas}, F. \& {Morbidelli}, A. 1996, Celestial Mechanics and Dynamical
  Astronomy, 64, 209

\bibitem[{{Tsiganis} {et~al.}(2002){Tsiganis}, {Varvoglis}, \&
  {Hadjidemetriou}}]{Tsiganis2002}
{Tsiganis}, K., {Varvoglis}, H., \& {Hadjidemetriou}, J.~D. 2002, \icarus, 159,
  284

\bibitem[{{van Woerkom}(1948)}]{VanWoerkom1948}
{van Woerkom}, A.~J.~J. 1948, \bain, 10, 445

\bibitem[{{Vokrouhlick{\'y}} \& {Farinella}(1998)}]{VF1998}
{Vokrouhlick{\'y}}, D. \& {Farinella}, P. 1998, \aj, 116, 2032

\bibitem[{{Vokrouhlick{\'y}} \& {Farinella}(1999)}]{VF1999}
{Vokrouhlick{\'y}}, D. \& {Farinella}, P. 1999, \aj, 118, 3049

\bibitem[{{Vokrouhlick{\'y}} \& {Farinella}(2000)}]{VF2000}
{Vokrouhlick{\'y}}, D. \& {Farinella}, P. 2000, \nat, 407, 606

\bibitem[{{Walsh} {et~al.}(2011){Walsh}, {Morbidelli}, {Raymond}, {O'Brien}, \&
  {Mandell}}]{Walsh2011}
{Walsh}, K.~J., {Morbidelli}, A., {Raymond}, S.~N., {O'Brien}, D.~P., \&
  {Mandell}, A.~M. 2011, \nat, 475, 206

\bibitem[{{Werner}(2019)}]{Werner2019}
{Werner}, S.~C. 2019, \maps, 54, 1182

\bibitem[{{Werner} {et~al.}(2023){Werner}, {Bultel}, \& {Rolf}}]{Werner2023}
{Werner}, S.~C., {Bultel}, B., \& {Rolf}, T. 2023, \psj, 4, 147

\bibitem[{Werner {et~al.}(2014)Werner, Ody, \& Poulet}]{WernerOdy2014}
Werner, S.~C., Ody, A., \& Poulet, F. 2014, Science, 343, 1343

\bibitem[{{Wetherill}(1977)}]{Wetherill1977}
{Wetherill}, G.~W. 1977, Lunar and Planetary Science Conference Proceedings, 1,
  1

\bibitem[{{Yabushita}(1980)}]{Yabushita1980}
{Yabushita}, S. 1980, \aap, 85, 77

\end{thebibliography}
\begin{appendix}
\nolinenumbers
\section{Survival function uncertainty and the need for high N}
\label{sec:highn}
In Section~\ref{sec:results} I plotted the survival function versus time. Both Genga and RMVS3 write the number of
planetesimals in the system to disk at regular time intervals. I computed the average number of planetesimals
at each output step from all simulations in each set and then plotted this mean value as a function of time. This is
instructive, but it does not yield any information about the uncertainty in its value. A naive way would be to compute
the standard deviation at each output interval, but instead I chose to rely on the much more rigorous model of
\citet{KaplanMeier1958}.\\

\begin{figure}
\resizebox{\hsize}{!}{\includegraphics{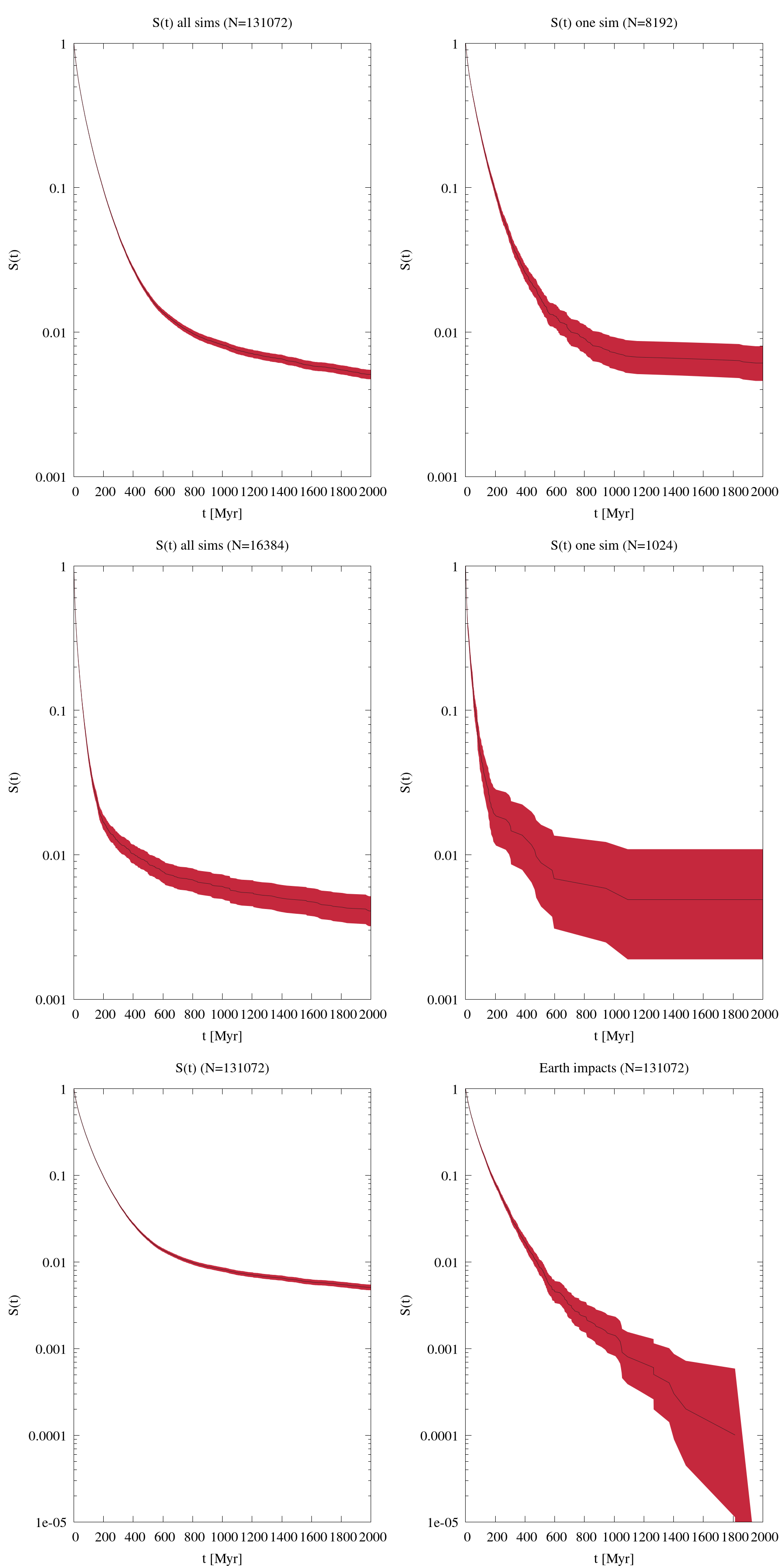}}
\caption{\label{fig:surv} Survival functions using the Kaplan-Meier estimate for all simulations combined (left panels)
and a single simulation (right panels). The $2\sigma$ uncertainty estimate is shaded. See text for details.}
\end{figure}

I made use of the \texttt{lifelines} Python software suite \citep{Davidson-Pilon2019} to compute the Kaplan-Meier
statistic; it uses the exponential Greenwood estimator \citep{Greenwood1926} to compute the $2\sigma$ confidence
interval. Rather than output the number of planetesimals remaining at fixed time intervals \texttt{lifelines} requires
the time of death of each planetesimal in the simulations(s) in a file sorted in ascending order. A second column with
an index of 1 (died) or 0 (survived) is listed next to each time; removing this column will allow \texttt{lifelines} to
compute the dynamical lifetime of the planetesimals rather than the survival function. The outuput for the ABI model is
shown in the top panels of Fig.~\ref{fig:surv}. The left top panel shows the survival function with its uncertainty
range from the Kaplan-Meier analysis combining all the fates from all simulations ($N=131072$). After 2~Gyr $S=0.51\pm
0.04\%$ ($2\sigma$), so that the uncertainty range is only 0.08\%; the relative uncertainty is about 15\%. The top
right panel shows the same but for just a single simulation ($N=8192$). After 2~Gyr $S=0.61^{+0.15}_{-0.18}\%$: the
uncertainty range is much greater and the relative uncertainty is about 54\%, which is rather high; the
uncertainty interval decreases as $N^{-1/2}$. This simple example shows why simulations need to begin with a high
number of planetesimals, not just in aggregate but also in individual simulations so as to keep the uncertainty in the
survival function low . To illustrate, for the EVJS case, shown in the middle panels of Fig.~\ref{fig:surv}, with
Genga after 2~Gyr $S=0.41^{+0.11}_{-0.09}\%$ for all simulations combined ($N=16384$), while for a single simulation
$N=1024$ and at the end $S=0.49^{+0.60}_{-0.30}\%$, which is a confidence interval of a factor of 5 (0.2\% to 1.1\%).
These results imply that the uncertainty interval for impacts onto the terrestrial planets will be even greater,
especially at late times when impacts are few and spaced far apart in time. Indeed, this is the case the botton panels
of Fig.~\ref{fig:surv} shows the survival function of the ABI simulations (left) and the impacts onto Earth (right).
After 1.8~Gyr the uncertainty interval in the impact chronology on Earth is two order of magnitude.

\section{Hyperexponential fits}
\label{sec:hyper}
Table~\ref{tab:chronfithyp} shows the fitting constants for the hyperexponential distribution. For most sets the last
exponential term was replaced with a term of the form $q-p\ln\left(\frac{1+t}{{\rm Myr}}\right)$ was added; these cases
are listed in the table in italics.
\begin{table*}
    \caption{Hyperexponential fitting constants.}
    \begin{tabular}{l|ccccc}
Model&  $\alpha_1,\,\tau_1$ & $\alpha_2,\,\tau_2$ & $\alpha_3,\,\tau_3$ & $\alpha_4,\,\tau_4$ & $p,\, q$ \\
\\ \hline
     EV & 0.807, 92.6 & 0.151, 281 & 0.067, 8770 & - & - \\
     {\it EV} & {\it 0.842, 108} & - & - & - & {\it 0.0221, 0.219}  \\
     EVM & 0.548, 84.2 & 0.397, 227 & 0.072, 3390 & - & - \\
     {\it EVM} & {\it 0.680, 98.6} & {\it 0.254, 320} & - & - & {\it 0.00638, 0.095} \\
     EVJ & 0.384, 6.28 & 0.552, 34.6 & 0.047, 161 & 0.020, 5560 & - \\
     {\it EVJ} & {\it 0.371, 6.20} & {\it 0.541, 33.7} & {\it 0.049, 126} & - & {\it 0.00390, 0.044} \\
     EVMJ & 0.193, 4.00 & 0.311, 13.0 & 0.476, 44.6 & 0.029, 280 & - \\
     EVJS & 0.479, 6.25 & 0.476, 31.8 & 0.034, 140 & 0.013, 3530 & - \\
     {\it EVJS} & {\it 0.462, 6.13} & {\it 0.461, 30.2} & {\it 0.047, 91.6} & - & {\it 0.00346, 0.034} \\
     EVMJS & 0.351, 4.81 &  0.351, 17.8 & 0.287, 50.6 & 0.016, 314 & - \\
     MJ & 0.328, 31.3 & 0.526, 173 & 0.069, 4470 & - & -\\
     {\it MJ} & {\it 0.281, 32.1} & {\it 0.494, 167} & - & - & {\it 0.0163, 0.168}\\
     MJS & 0.352, 18.3 & 0.536, 105 & 0.026, 2300 & - & - \\
     {\it MJS} & {\it 0.403, 0.923} & {\it 0.335, 26.4} & {\it 0.469, 112} & - & {\it 0.00630, 0.060} \\
     EVJ/M & 0.460, 67.4 & 0.500, 211 & 0.049, 5380 & - & -\\
     {\it EVJ/M} & {\it 0.472, 72.4} & {\it 0.454, 219} & - & - & {\it 0.00778, 0.093} \\
     EVJS/M & 0.020, 20.4 & 0.571, 83.7 & 0.398, 150 & 0.014, 2920 & - \\
     {\it EVJS/M} & {\it 0.013, 30.7} & {\it 0.525, 82.2} & {\it 0.431, 145} & - & {\it 0.00391, 0.037} \\ \hline
     ABI & 0.180, 12.0 & 0.470, 50.7 & 0.349, 130 &  0.015, 2240 & - \\
     {\it ABI} & {\it 0.171, 12.3} & {\it 0.448, 50.0} & {\it 0.356, 126} & - & {\it 0.00464, 0.041} \\
     DD & 0.213, 16.3 & 0.537, 68.2 & 0.201, 174 & 0.052, 4100 & - \\
     {\it DD} & {\it 0.189, 17.8} & {\it 0.449, 65.5} & {\it 0.245, 142} & - & {\it 0.0129, 0.130} \\
     GT & 0.155, 5.86 & 0.500, 28.6 & 0.319, 75.0 & 0.019, 1044 & - \\
     {\it GT} & {\it 0.143, 6.00} & {\it 0.475, 28.2} & {\it 0.324, 71.9} & - & {\it 0.00650, 0.052}
    \end{tabular}
    \tablefoot{Fits are from Genga simulations. Time is in units of Myr.}
    \label{tab:chronfithyp}
\end{table*}

\section{Genga vs RMVS3}
\label{sec:gvsr}
The N-body codes SWIFT RMVS3 and Genga do not exactly yield the same evolution. Even though in Fig.~\ref{fig:decayall}
the survival functions for both codes mostly look rather similar, Genga records fewer impacts than RMVS3. A detailed
comparison is beyond the scope of this manuscript, but suffice to say that one difference is in the manner in which
both codes treat close encounters. The nominal version of RMVS3, which I used here, reduces the time step by a factor
of 10 once a planetesimal is within 3.5 Hill radii of a planet; once it ventures inside the Hill radius the
planetesimal is considered to be on an orbit centered on the planet, and the time step is further reduced by a factor of
3. Genga employs the smooth transition method from the Mercury integrator \citep{Chambers1999}, wherein the very close
encounters are integrated with a Bulirsch-Stoer integrator rather than the fixed time step symplectic method of RMVS3.

\begin{figure*}
\resizebox{\hsize}{!}{\includegraphics{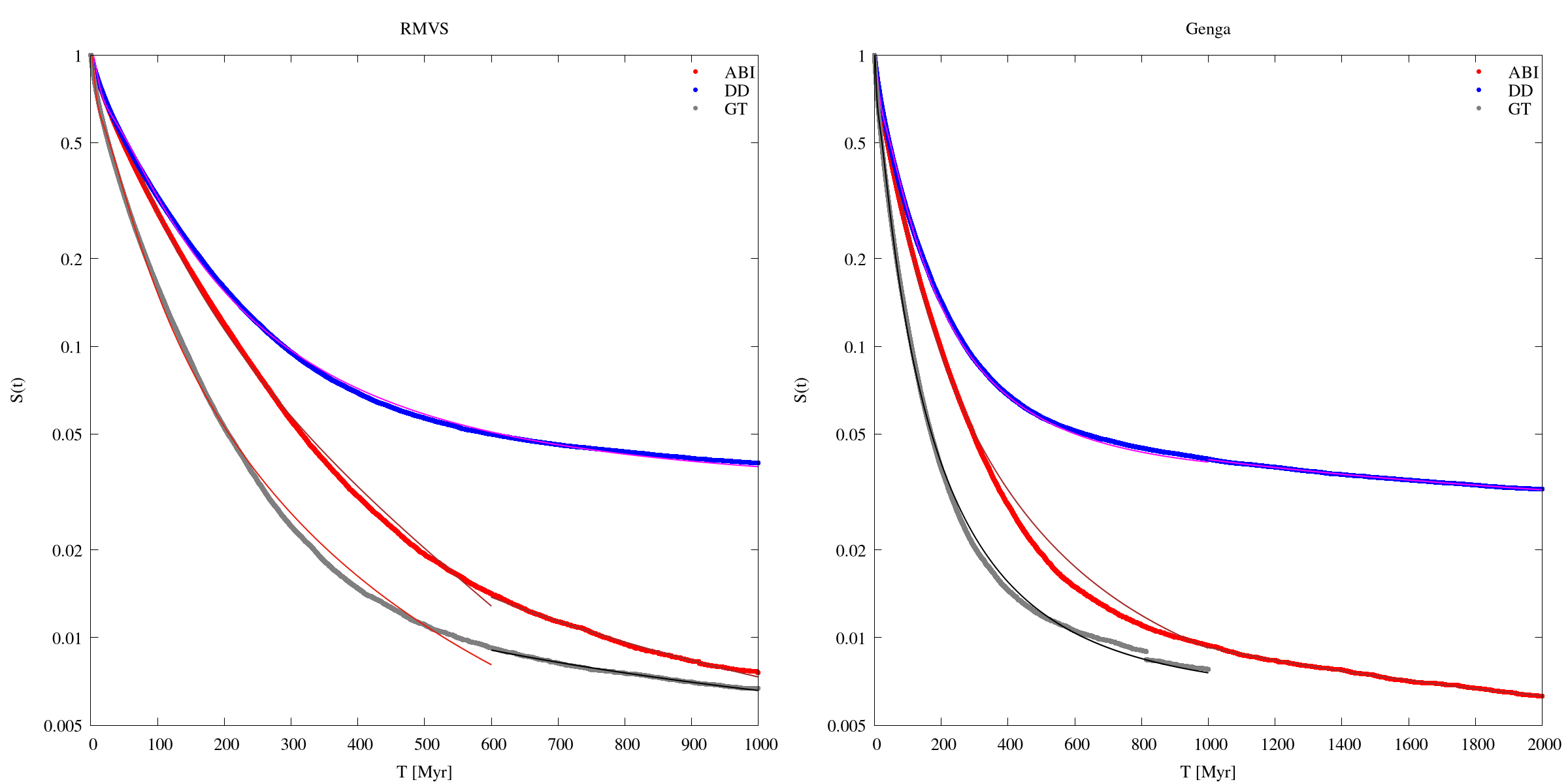}}
\caption{\label{fig:decaygtabidd} Survival function for GT, ABI and DD from both RMVS3 (left) and Genga (right).}
\end{figure*}

\begin{figure*}
\resizebox{\hsize}{!}{\includegraphics{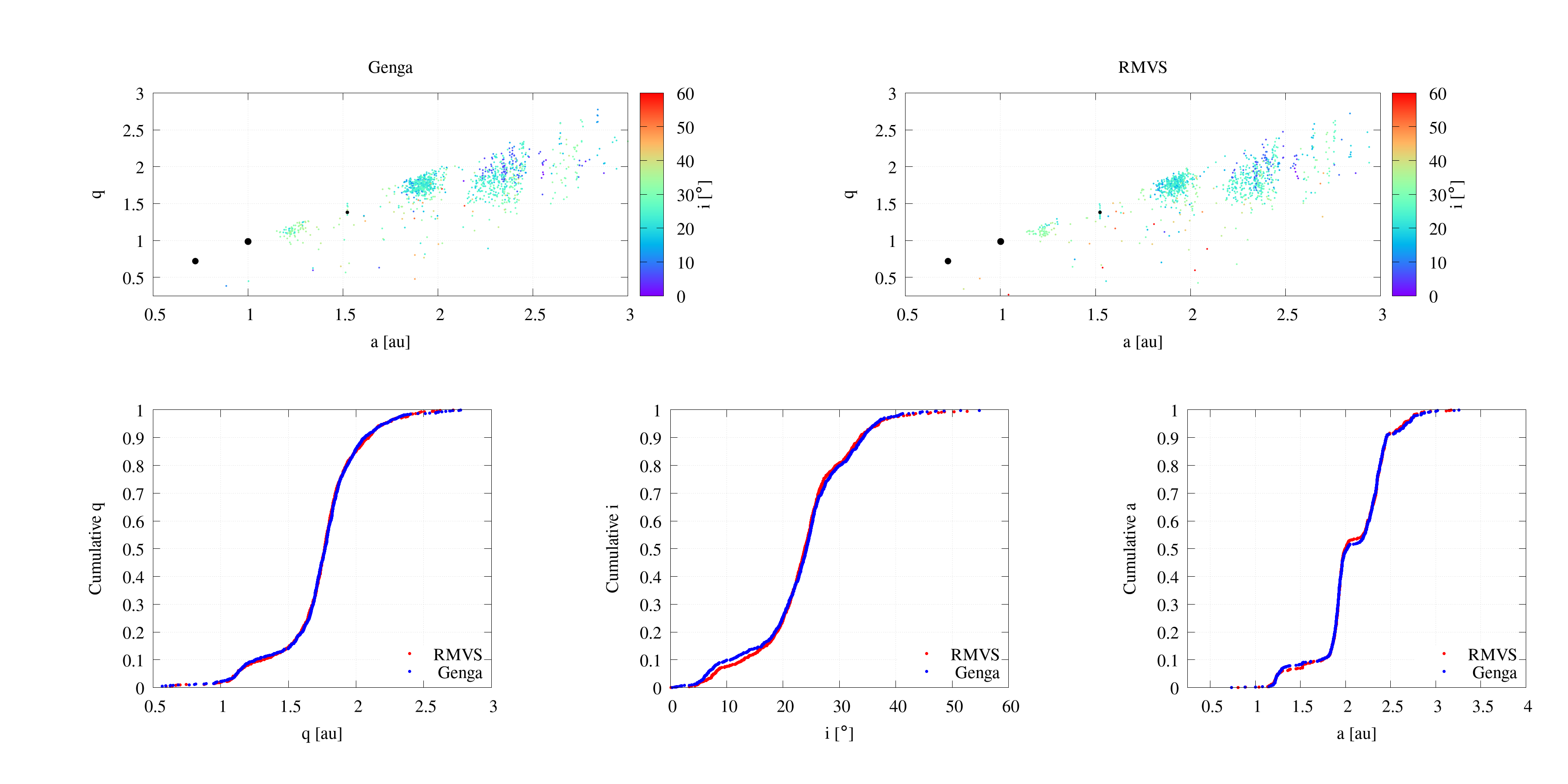}}
\caption{\label{fig:endabi} End distributions of planetesimals for the ABI case after 1 Gyr from RMVS3 (red) and Genga
(blue).}
\end{figure*}

I show in Fig.~\ref{fig:decaygtabidd} the survival functions and their fits for the GT, ABI and DD cases with both
RMVS3 and Genga. It is clear that there are differences in the rates of decline between both codes. Yet when I plot the
distribution of planetesimals at 1~Gyr for both Genga and RMVS3 for the ABI case in Fig.~\ref{fig:endabi}, both the
orbital distributions and the cumulative distributions of the semi-major axis, inclination and perihelion are all very
similar. Since I am dealing with a chaotic system it will have to suffice to say that differences in the survival
function are probably the result of the underlying chaotic dynamics.

\end{appendix}

\end{document}